\documentclass[11pt,a4paper]{article}
\usepackage[margin=25mm,headheight=14pt]{geometry}
\usepackage{amsmath,amssymb,amsthm,booktabs,graphicx}
\usepackage[round,authoryear]{natbib}
\usepackage{xcolor}
\usepackage[colorlinks=true,allcolors=blue!45!black]{hyperref}
\usepackage{microtype,placeins}

\hypersetup{pdftitle={When do time-to-detection surveys give finite abundance estimates?},pdfauthor={Huynh Huu Dinh}}
\newcommand{\E}{\mathbb E}
\newcommand{\Prob}{\mathbb P}
\DeclareMathOperator{\Var}{Var}
\DeclareMathOperator{\Cov}{Cov}
\DeclareMathOperator{\Pois}{Poisson}
\newcommand{\op}{o_{\mathbb P}}
\newcommand{\Op}{O_{\mathbb P}}
\newcommand{\stir}[2]{\left\{\begin{matrix}#1\\#2\end{matrix}\right\}}
\newtheorem{theorem}{Theorem}
\newtheorem{corollary}[theorem]{Corollary}
\newtheorem{proposition}[theorem]{Proposition}
\theoremstyle{remark}

\title{\bfseries When do time-to-detection surveys give finite abundance estimates?\\[4pt]
\large Likelihood boundaries and rare-detection limits for single and repeated visits}
\author{Huynh Huu Dinh\\[3pt]
\small Faculty of Fundamental Science, Industrial University of Ho Chi Minh City\\
\small 12 Nguyen Van Bao Street, Hanh Thong Ward, Ho Chi Minh City, Vietnam\\
\small \href{mailto:huynhhuudinh@iuh.edu.vn}{huynhhuudinh@iuh.edu.vn}\enspace $\cdot$\enspace
\href{https://orcid.org/0000-0001-9762-0203}{ORCID 0000-0001-9762-0203}}
\date{}

\begin{document}
\maketitle

\begin{abstract}
A time-to-detection survey records the first encounter with a species or the end of the observation window. Even when the model identifies mean abundance, the likelihood can have a finite supremum approached only as abundance diverges and individual detection vanishes. Under Poisson abundance and exponential detection, we derive an exact criterion for one visit and a sufficient score criterion for repeated visits. With equal survey durations, a sample with detections but no repeatedly detected site has its optimum at infinite abundance. A three-site example shows why the score alone can fail otherwise. For $m$ sites, fixed mean abundance $\lambda$ and small individual detection probability $p$, the transition occurs at $m\lambda p^3$ for one visit and $mp^2$ for repeated visits. The first limit is Gaussian. In the second, the entire profile in inverse abundance converges on compact sets to a Poisson log likelihood. A second-order normal fluctuation resolves ties at integer thresholds. We derive the resulting limits for likelihood sets and compare them with finite-sample simulations. At 385 paired bird-survey points, all homogeneous estimates were finite, yet the model failed a goodness-of-fit check for each of eight species. Two-state and Weibull detection models gave abundance estimates within $4.3\%$ of one another. Survey analyses should report whether a finite estimate exists, whether the data constrain large abundance, and how well the fitted model predicts timing and repeated detections.
\end{abstract}

\section{Introduction}\label{sec:intro}
An observer surveys a site for ten minutes and records the first minute in which a bird species is heard. If detections are rare, even hundreds of such observations can leave the upper end of an abundance estimate almost entirely undetermined. In a simulation with mean abundance one and individual detection probability 0.2, 385 sites yielded finite estimates in over $70\%$ of samples, yet over $92\%$ of the corresponding likelihood sets had no finite upper bound. A second visit changes the statistical problem because a repeated detection at the same site carries information about the number of individuals available on both visits.

Time-to-detection (TTD) methods grew out of work on occupancy, survey duration and imperfect detection \citep{mackenzie,garrard,bornand,henry,halstead,pri22}. The dependence of detectability on abundance \citep{mccarthy} allows first encounters to inform abundance without identifying individual animals \citep{strebel}. Exact likelihoods are available \citep{haines2023}, and a general framework accommodates heterogeneous detection and inter-visit dependence \citep{pri}. The computational formula leaves open a basic question. For which observed samples is the supremum attained at finite abundance?

Related problems occur in removal sampling \citep{zippin,seber} and count-based $N$-mixture models \citep{roy,dennis}. In a two-visit binary survey, heterogeneity induced by shared abundance creates positive association \citep{rn}. A TTD record also carries information through the distribution of the event time within a visit. For one visit the Poisson--exponential model has a defective Gompertz survival function, linking the problem to likelihood estimation for Gompertz laws \citep{len,ghi}. Grouping the times produces a complementary log-log model \citep{pg}. The separation of abundance and detection from one visit depends on assumptions about this timing distribution \citep{soly12,knape}.

We show how timing and association enter a common boundary score. The score gives an exact rule in specific designs, but a negative score can coexist with a better interior maximum. Our main result explains why the score nevertheless classifies the global optimum with probability tending to one in the repeated-visit critical regime. On that scale a finite number of repeated detections determines the limiting profile. Even when the first-order limit places mass precisely at the decision threshold, the next order determines what fraction of samples have an infinite estimate.

Sections~\ref{sec:model} and \ref{sec:exist} give finite-sample criteria. Section~\ref{sec:rare} derives the two limiting regimes, including the profile likelihood at fixed inverse abundance. Section~\ref{sec:ident} examines the assumptions behind the boundary. A companion study \citep{companion} develops nonparametric estimation and efficiency theory from the same two-threshold identity and uses the same eight species. Here we use that identity to distinguish restrictions on binary margins and to assess sensitivity to closure. Sections~\ref{sec:sim} and \ref{sec:field} examine likelihood support, upper tails and model fit. Proofs and additional numerical results appear in Appendices~\ref{app:proofs} and \ref{app:num}.

\section{Model, likelihood and the infinite-abundance boundary}\label{sec:model}
\subsection{Observation model}
Consider $m$ independent sites, each visited $J\geq1$ times. Abundance $N_i$ is constant across visits. Conditional on $N_i$, individuals are detected independently, and on visit $j$ an individual is still undetected at time $t$ with probability $w_j(t)$, independently across visits. Let $T_{ij}$ be the time of the first detection of the species on visit $j$, with $T_{ij}=\infty$ if no individual is detected, and let $\varphi(s)=\E s^{N_i}$ be the probability generating function of abundance. Then
\begin{equation}\label{eq:pgf}
 \Prob(T_{i1}>t_1,\ldots,T_{iJ}>t_J)=\varphi\Big(\prod_{j=1}^J w_j(t_j)\Big).
\end{equation}
The \emph{homogeneous model} takes $N_i\sim\Pois(\lambda)$ and $w_j(t)=e^{-rt}$, with individual detection rate $r>0$. Its joint survival function is
\begin{equation}\label{eq:model}
 \Prob(T_{i1}>t_1,\ldots,T_{iJ}>t_J)=\exp\Big\{-\lambda\Big(1-e^{-r\sum_jt_j}\Big)\Big\}.
\end{equation}
Exact detections in the homogeneous model occur at strictly positive times almost surely. Survey $j$ at site $i$ ends at a fixed time $\tau_{ij}>0$. We observe $X_{ij}=\min(T_{ij},\tau_{ij})$ and $\delta_{ij}=1\{T_{ij}\leq\tau_{ij}\}$. With a common duration $\tau$, the individual detection probability is $p=1-e^{-r\tau}$ and the probability of detecting the species on one visit is $1-e^{-\lambda p}$. Sections~\ref{sec:exist}--\ref{sec:rare} concern the homogeneous model. Section~\ref{sec:ident} also considers alternatives to \eqref{eq:pgf}.

For one visit, \eqref{eq:model} has hazard $h(t)=\lambda re^{-rt}$, which decreases because a long wait increasingly favors sites with few individuals. Identification follows from two cutpoints $u$ and $2u$: with $H=-\log S$, $H(2u)/H(u)-1=e^{-ru}$ and $\lambda=H(u)/(1-e^{-ru})$. This argument uses population probabilities. Empirical survival fractions need not satisfy the same strict inequalities, which is why a finite estimate can fail to exist in a particular sample.

\subsection{Likelihood}
Write $S_i=\sum_jX_{ij}$ for the total exposure at site $i$, $d_i=\sum_j\delta_{ij}$ for its number of detected visits, $D=\sum_id_i$, $A=\sum_iS_i$, $B=\sum_id_iS_i$ and
\[
 P=\sum_i\binom{d_i}{2},
\]
the number of pairs of visits on which the same site was detected. For one visit $P=0$. Let $\mathcal T_d(z)=\sum_{k=0}^d\stir dk z^k$ denote the Touchard polynomial, where $\stir dk$ is a Stirling number of the second kind and $\mathcal T_0=1$. Conditional independence and the Poisson exponential generating function give the exact-time likelihood of site $i$,
\begin{equation}\label{eq:lik}
 L_i(\lambda,r)=r^{d_i}\E\big[N_i^{d_i}e^{-rN_iS_i}\big]
 =r^{d_i}e^{-\lambda(1-e^{-rS_i})}\mathcal T_{d_i}(\lambda e^{-rS_i}).
\end{equation}
For instance $\mathcal T_1(z)=z$, $\mathcal T_2(z)=z^2+z$ and $\mathcal T_3(z)=z^3+3z^2+z$. The formula requires no truncation of the abundance distribution. Put $\theta=\lambda r$ and
\[
 g_r(s)=\int_0^se^{-ru}\,du=\frac{1-e^{-rs}}r,\qquad g_0(s)=s .
\]
An equivalent and numerically stable form is
\begin{equation}\label{eq:stable}
 L_i(\theta,r)=e^{-\theta g_r(S_i)}\sum_{k=0}^{d_i}\stir{d_i}k\theta^kr^{d_i-k}e^{-krS_i}.
\end{equation}
For one visit this reduces to $\ell(\theta,r)=D\log\theta-rB-\theta A_r$ with $A_r=\sum_ig_r(S_i)$.

When only the bin of the first detection is recorded, a detected visit reports an interval $(l_{ij},u_{ij}]$. By \eqref{eq:pgf} and inclusion--exclusion over the detected visits $E_i=\{j:\delta_{ij}=1\}$,
\begin{equation}\label{eq:grouped}
 L_i^{g}=\sum_{C\subseteq E_i}(-1)^{|C|}\,\varphi\Big(\prod_{j\notin E_i}w_j(\tau_{ij})\prod_{j\in E_i\setminus C}w_j(l_{ij})\prod_{j\in C}w_j(u_{ij})\Big).
\end{equation}
For the homogeneous model the argument of $\varphi$ is $\exp\{-r(s_i^*+\sum_{j\in C}(u_{ij}-l_{ij}))\}$ with $s_i^*=\sum_{j\notin E_i}\tau_{ij}+\sum_{j\in E_i}l_{ij}$. With equal bins and a common duration, the data reduce to counts of the $(K+1)^J$ possible site records, which makes fitting and parametric bootstrapping fast.

\subsection{The infinite-abundance boundary}
The likelihood \eqref{eq:stable} extends continuously to $r=0$ at $\theta>0$, where $L_i(\theta,0)=\theta^{d_i}e^{-\theta S_i}$. This is the model of independent censored exponential records with constant rate $\theta$. Every sequence approaching the parameter point $(\theta,0)$ from the interior has $r\to0$ and $\lambda=\theta/r\to\infty$. We call a fit at this point an \emph{infinite abundance fit}. The term describes where the likelihood attains its supremum. It does not mean that the biological population is infinite. When $D>0$ the boundary has the unique optimum $\widehat\theta_0=D/A$, with log likelihood $\ell_0=D\log(D/A)-D$. For grouped records with $K$ equal bins of width $\Delta$, let $L_{\rm b}$ be the total number of exposed bins over all visits, counting an event bin as exposed. The boundary likelihood is $(1-e^{-\theta\Delta})^De^{-\theta\Delta(L_{\rm b}-D)}$, with optimum $\widehat\theta_g=-\Delta^{-1}\log(1-D/L_{\rm b})$ when $0<D<L_{\rm b}$.

Throughout, $\ell_0$ denotes the \emph{maximized boundary log likelihood for the recording protocol in use}. In particular, for equal bins with $0<D<L_{\rm b}$,
\[
 \ell_0=D\log(D/L_{\rm b})+(L_{\rm b}-D)\log(1-D/L_{\rm b}).
\]
We distinguish a unique boundary optimum from a tie with an interior point. In the latter case a finite MLE exists even though the boundary has the same likelihood.
\section{When is the maximum likelihood estimate finite?}\label{sec:exist}
This section concerns the homogeneous model \eqref{eq:model}. We first show that the exact-time likelihood attains its maximum in an extended space that includes the boundary whenever $D>0$. The boundary score then answers the existence question exactly for one visit and partly for repeated visits.

\subsection{Existence in the extended model and the boundary score}
Write $\ell=\sum_i\log L_i$ and $\mathcal L(r)=\sup_{\theta>0}\ell(\theta,r)$ for the exact-time profile log likelihood in the extended parameter space $\{(\theta,r):\theta>0,r\geq0\}$.

\begin{theorem}[Existence and scalar profiling]\label{thm:exist}
Suppose $D>0$. The extended likelihood attains its maximum at some $\theta>0$ and $0\leq r<\infty$, and for each fixed $r\geq0$ the maximizing intercept is unique. If the maximum exceeds $\ell_0$, all maximizers are finite positive abundance fits. If no interior point attains or exceeds $\ell_0$, every maximizing sequence in the original parameter space has $r\to0$, $\lambda r\to D/A$ and $\lambda\to\infty$. If $D=0$, the supremum of the likelihood is one and there is no positive finite maximizer.
\end{theorem}

\begin{theorem}[Boundary score]\label{thm:score}
Suppose $D>0$. The right derivative of the profile log likelihood at zero is
\begin{equation}\label{eq:score}
 U_J=\mathcal L'(0+)=\frac{\widehat\theta_0}{2}\sum_iS_i^2-B+\frac{P}{\widehat\theta_0}.
\end{equation}
If $U_J>0$, every extended global maximizer has $r>0$ and at least one finite maximum likelihood estimate exists. If $U_J<0$, the boundary is a strict local maximum of the profile.
\end{theorem}

The score has a transparent decomposition. Put $M_{ij}=\delta_{ij}-\theta X_{ij}$, the residual of the counting process of visit $j$ under the boundary model. Then
\begin{equation}\label{eq:decomp}
 \partial_r\log L_i(\theta,0)=\sum_j\Big(\frac{\theta X_{ij}^2}2-\delta_{ij}X_{ij}\Big)
 +\frac1\theta\sum_{j<k}M_{ij}M_{ik}.
\end{equation}
The first part uses the timing of detections within visits. The second uses the association between visits after accounting for exposure. The second part vanishes for one visit, and it is not simply a covariance of binary detections, since the residuals depend on event and censoring times.

\subsection{An exact criterion for one visit and for samples without repeat detections}
If no site is detected on more than one visit ($P=0$), which is always the case with one visit, the profile likelihood is strictly concave and the score decides the outcome.

\begin{theorem}[Exact criterion when $P=0$]\label{thm:exact}
Suppose $D>0$ and $P=0$. A finite, unique maximum likelihood estimate exists if and only if $U_J>0$. If $U_J\leq0$, the boundary is the unique extended maximum. For one visit, $U_1=DG$ with the \emph{exposure gap}
\begin{equation}\label{eq:gap}
 G=\frac{\sum_iX_i^2}{2\sum_iX_i}-\frac{\sum_i\delta_iX_i}{D}.
\end{equation}
\end{theorem}

The exposure gap compares two means. The second term is the mean detection time. The first is the mean time of exposure: with $Y(t)=\sum_i1\{X_i\geq t\}$ the number of sites still at risk at time $t$, it equals $\int_0^\infty tY(t)\,dt/\int_0^\infty Y(t)\,dt$, so it uses all time at risk, including that of sites without detections. Under a constant hazard, detections are spread like exposure. A decreasing hazard moves them earlier. If detections are not earlier than exposure, the best fit stays at the constant hazard. When every site has a detection, \eqref{eq:gap} is positive if and only if the coefficient of variation (variance divisor $m$) of the detection times exceeds one. The complete times $(1,2,3)$ give an infinite abundance fit, whereas $(1,1,10)$ give a positive gap of $0.25$. The number of detections alone cannot distinguish the two.

\paragraph{Equal time bins.} Suppose each one-visit survey of length $K\Delta$ is divided into $K\geq2$ bins of width $\Delta$, indexed $j=0,\ldots,K-1$. Let $Y_j$ be the number of sites at risk at the start of bin $j$, $d_j$ the number of first detections in bin $j$, $L_{\rm b}=\sum_jY_j$ and $D=\sum_jd_j$. With $b=r\Delta$ and $a=\log\{\lambda(1-e^{-b})\}$ the integrated hazard in bin $j$ is $z_j=e^{a-bj}$, and
\begin{equation}\label{eq:groupone}
 \ell(a,b)=\sum_j\{d_j\log(1-e^{-z_j})-(Y_j-d_j)z_j\}.
\end{equation}

\begin{theorem}[Grouped times, one visit]\label{thm:bins}
Suppose at least one detection occurs after bin zero. A unique finite maximum exists if and only if
\begin{equation}\label{eq:gtest}
 G_K=\frac{\sum_j jY_j}{L_{\rm b}}-\frac{\sum_j jd_j}{D}>0 .
\end{equation}
If $G_K\leq0$ under the same assumption, every maximizing sequence has $b\to0$, $e^a\to-\log(1-D/L_{\rm b})$ and $\lambda\to\infty$. If $0<D<m$ and all detections occur in bin zero, the supremum instead requires $b\to\infty$ and $\lambda\to-\log(1-D/m)$. If every site has a first-bin detection, only $e^a\to\infty$ is required. With $D=0$ the supremum requires $e^a\to0$.
\end{theorem}

For implementation, let $n_i$ be the number of bins observed at site $i$, including the bin of its first detection. Then $L_{\rm b}=\sum_in_i$, $\sum_jjY_j=\sum_in_i(n_i-1)/2$ and $\sum_jjd_j=\sum_i\delta_i(n_i-1)$, so the test needs only integer arithmetic. Assigning midpoint times to binned records changes the exposure in each event bin and, in general, the outcome of the test. As $\Delta\downarrow0$ at fixed duration, $\Delta G_K\to G$. Criterion \eqref{eq:gtest} is the first-detection analogue of the requirement that removal catches decline on average across passes \citep{zippin,seber}. Here sites leave the risk set after their first record, so the reference is the mean bin index weighted by exposure.

\begin{corollary}[No repeat detections with equal durations]\label{cor:nopairs}
Let $J\geq2$, $\tau_{ij}=\tau$, $D>0$ and $P=0$. The unique extended maximum is at infinite abundance, both for exact records and for $K\geq2$ equal bins per visit. For grouped records this conclusion includes samples with all detections in the first bin.
\end{corollary}
\begin{proof}
For exact records, $\sum_iS_i^2/(2A)\leq J\tau/2$, whereas $B/D>(J-1)\tau\geq J\tau/2$. Apply Theorem~\ref{thm:exact}. For grouped records put $S(t)=\exp\{-\lambda(1-e^{-rt})\}$. A site without detections contributes $S(J\tau)$. If its only detection is in bin $j$, it contributes
\[
 S(v\Delta)-S((v+1)\Delta),\qquad v=(J-1)K+j .
\]
Thus its likelihood contribution equals that of one survey with $JK$ bins and the event in bin $v$. The exposure-weighted mean bin index is at most $(JK-1)/2$ because the risk counts are nonincreasing. Every event index is at least $(J-1)K>(JK-1)/2$. Theorem~\ref{thm:bins} applies to these transformed records.
\end{proof}

The same-site pairing matters. For example, when $J=2$ a first-minute detection paired with a nondetection contributes an effective waiting time of at least one complete survey. It cannot by itself overturn the conclusion of the corollary.
\paragraph{Covariates on abundance.} Suppose $\log\lambda_i=x_i^\top\beta$ with covariates $x_i\in\mathbb R^q$ including an intercept and a common rate $r$, one visit per site. Write $\theta_i=\lambda_ir=\exp(x_i^\top\gamma)$, where $\gamma$ equals $\beta$ with $\log r$ added to the intercept, and let $\mathbf X$ have rows $x_i^\top$.

\begin{proposition}[Abundance covariates]\label{prop:cov}
Suppose $D>0$, $\mathbf X$ has full column rank, and no nonzero $\xi\in\mathbb R^q$ has $x_i^\top\xi\leq0$ at all sites and $x_i^\top\xi=0$ at every site with a detection. Let $\widehat\gamma_0$ maximize the exponential regression likelihood $\sum_i\{\delta_ix_i^\top\gamma-e^{x_i^\top\gamma}X_i\}$ and put $\widehat\theta_{i0}=\exp(x_i^\top\widehat\gamma_0)$. A finite, unique maximum likelihood estimate of $(\beta,r)$ exists if and only if
\begin{equation}\label{eq:covtest}
 G_x=\frac12\sum_i\widehat\theta_{i0}X_i^2-\sum_i\delta_iX_i>0 .
\end{equation}
Otherwise every maximizing sequence has $r\to0$, $\gamma\to\widehat\gamma_0$ and $\lambda_i\to\infty$ at every site.
\end{proposition}
Without covariates $\widehat\theta_{i0}=D/A$ and $G_x=DG$. The intercept score gives $\sum_i\widehat\theta_{i0}X_i=D$, so \eqref{eq:covtest} again compares an exposure-weighted mean time with the mean event time, now with site weights from the fitted exponential regression. Covariates on the detection rate are not covered, because the boundary is then reached when the rates of only some covariate groups vanish.

\subsection{Repeated visits: the score is sufficient but not necessary}\label{sec:counter}
When some site is detected twice, the pair term in \eqref{eq:score} favors a finite estimate, but the profile need no longer be concave. Take three sites, two visits of unit length and the records in Table~\ref{tab:counter}, where $1^+$ denotes censoring. Here $D=4$, $A=4.92$, $P=2$, $\widehat\theta_0=100/123$ and $U_2=-0.00504065\ldots<0$. The boundary log likelihood is $\ell_0=-4.82805668\ldots$. Substituting $\lambda=2.71$ and $r=0.30$ in \eqref{eq:lik} gives $-4.81720220\ldots$, strictly larger, and a numerical profile search gives a maximum of $-4.80429\ldots$ near $r=0.52$, $\lambda=1.70$. The single interior value suffices for the counterexample. It exceeds $\ell_0$ by more than $0.0108$. By continuity the phenomenon persists in an open neighborhood of these times. Thus a first-order diagnostic cannot classify every repeated-visit sample, and a nonpositive score must be followed by a comparison of the whole profile with $\ell_0$.

\begin{table}[!htbp]
\centering\small
\caption{Exact-time records of the counterexample in Section~\ref{sec:counter}.}\label{tab:counter}
\begin{tabular}{ccccc}
\toprule
Site & Visit 1 & Visit 2 & $S_i$ & $d_i$\\
\midrule
1 & 0.66 & 0.66 & 1.32 & 2\\
2 & $1^+$ & $1^+$ & 2.00 & 0\\
3 & 0.80 & 0.80 & 1.60 & 2\\
\bottomrule
\end{tabular}
\end{table}

\paragraph{Grouped records.} For each detected visit let $\mu_{ij}$ and $\nu_{ij}$ be the first and second moments of an exponential variable of rate $\widehat\theta_g$ truncated to the recorded interval, for example $\mu_{ij}=\int_l^ute^{-\widehat\theta_gt}dt/\int_l^ue^{-\widehat\theta_gt}dt$. For undetected visits put $\mu_{ij}=\tau_{ij}$ and $\nu_{ij}=\tau_{ij}^2$. Define $M_i^g=\sum_j\mu_{ij}$ and $Q_i^g=\sum_j\nu_{ij}+2\sum_{j<k}\mu_{ij}\mu_{ik}$.

\begin{theorem}[Grouped boundary score]\label{thm:grouped}
Suppose that $K\geq2$ equal bins are used and at least one detection is recorded after the first bin. The grouped profile derivative at zero is
\begin{equation}\label{eq:gscore}
 U_J^g=\frac{\widehat\theta_g}2\sum_iQ_i^g-\sum_id_iM_i^g+\frac{P}{\widehat\theta_g}.
\end{equation}
If $U_J^g>0$, at least one finite global maximum exists and all extended maximizers are interior.
\end{theorem}
For $J=1$, \eqref{eq:gscore} is a positive multiple of $G_K$, so Theorem~\ref{thm:bins} gives the converse in that case (Appendix~\ref{app:proofs}). For repeated visits the pair term persists when time is grouped.

\subsection{Likelihood support and posterior tails}
Let $\ell_{\max}$ denote the extended maximum, $W=2(\ell_{\max}-\ell_0)$ the likelihood gain over the boundary and $\ell^*(v)=\sup_{r>0}\ell(vr,r)$ the profile at abundance $v$. For $d>0$ define $\mathcal C_d=\{v>0:2(\ell_{\max}-\ell^*(v))\leq d\}$.

\begin{proposition}[Likelihood support for large abundance]\label{prop:support}
For exact records with $D>0$, or equal-bin records with a detection after the first bin, $\lim_{v\to\infty}\ell^*(v)=\ell_0$ for every $J\geq1$. Hence $\mathcal C_d$ is bounded above if $d<W$ and unbounded above if $d>W$.
\end{proposition}
At equality the limit alone does not decide boundedness. A finite optimum can have small $W$. We use likelihood sets to measure support and assess their coverage separately. With one visit, exact times, common censoring and fixed $\theta>0$, the boundary embeds in the regular hazard family $\log h(t)=\log\theta-rt$ for real $r$. The usual one-sided null law then gives equal weights to zero and $\chi^2_1$ \citep{chern,selfliang}. The rare-detection sequences below also send $\theta$ to zero.

\begin{proposition}[Posterior tail]\label{prop:bayes}
Suppose $D>0$ with exact records, and let $r$ have a prior density $\pi_r$, independent of $\lambda$, that is bounded, continuous and positive at zero. Then, as $\lambda\to\infty$,
\[
 \lambda\int_0^\infty\prod_iL_i(\lambda,r)\,\pi_r(r)\,dr\ \longrightarrow\ \pi_r(0)\frac{D!}{A^{D+1}}>0 .
\]
\end{proposition}
For these data the upper posterior density is asymptotically proportional to $\pi_\lambda(\lambda)/\lambda$. A flat prior on abundance gives an improper posterior. A prior proportional to $1/\lambda$ gives a proper posterior with infinite mean. Properness at zero follows because the contribution from any detected site is bounded by a constant times $\Prob(N_i>0)=O(\lambda)$ uniformly in $r$, and the other contributions are bounded. These claims use independence of the priors and a positive rate density at zero. The entire likelihood still matters for posterior quantiles.
\section{How often is the estimate infinite when detection is rare?}\label{sec:rare}
Suppose all surveys have a common duration, measure time in units of it so that each window is $[0,1]$, and let the dimensionless rate be $\rho=\rho_m\downarrow0$ with true mean abundance $\lambda>0$ fixed. Then $p_m=1-e^{-\rho_m}\sim\rho_m$. Write $K=\infty$ for exact times and
\[
 \sigma_K^2=\frac{1-K^{-2}}{12},\qquad\sigma_\infty^2=\frac1{12},
\]
the variance of the uniform distribution on $[0,1]$ or on the $K$ points $0,1/K,\ldots,(K-1)/K$. Let $\mathcal B_m$ be the event that $D>0$ and the boundary is the unique extended global maximizer. For grouped records we also require a detection after the first bin. Limits are as $m\to\infty$. The symbol $\Rightarrow$ denotes convergence in distribution, $a_m\sim b_m$ means $a_m/b_m\to1$, and $\Op$, $\op$ are the usual stochastic order symbols. All statements in this section remain true with $\rho_m$ replaced by $p_m$.

\subsection{One visit: a normal limit at the scale \texorpdfstring{$m\lambda p^3$}{m lambda p cubed}}
\begin{theorem}[Rare detection, one visit]\label{thm:rare1}
Let $J=1$, $m\rho_m\to\infty$, and $K\geq2$ fixed or $K=\infty$. If $m\lambda\rho_m^3\to c\in[0,\infty]$, then
\begin{equation}\label{eq:limit1}
 \Prob(\mathcal B_m)\to\Phi(-\sigma_K\sqrt c),
\end{equation}
where $\Phi$ is the standard normal distribution function.
\end{theorem}
Conditional on detection, the event times differ from the exposure distribution by a shift of order $\rho$, while the number of detections is of order $m\lambda\rho$. The standardized shift is therefore of order $(m\lambda\rho^3)^{1/2}$. Taking $\rho_m=m^{-1/2}$ yields about $\sqrt m$ detections, yet the probability of an infinite fit tends to one half. Two bins retain $3/4$ of the squared limiting shift of exact times and ten bins retain $99/100$.

A local expansion also describes the spread of the finite estimates. Write $x_+=\max(x,0)$ and set $W=0$ when the optimum is at the boundary.

\begin{corollary}[Local likelihood, one visit]\label{cor:local}
Under Theorem~\ref{thm:rare1} with $0<c<\infty$, put $s=\sigma_K\sqrt c$ and $Z\sim N(0,1)$. With $\widehat\rho=0$ and $\widehat\lambda=\infty$ on $\mathcal B_m$,
\[
 \Big(\frac{\widehat\rho}{\rho_m},\ \frac{\widehat\lambda}{\lambda},\ W\Big)\Rightarrow
 \Big(\frac{(s+Z)_+}s,\ \frac s{(s+Z)_+},\ (s+Z)_+^2\Big),
\]
on the extended nonnegative line for the abundance coordinate, with division by zero read as infinity.
\end{corollary}
For $s=1$ the limiting probability of an infinite estimate is $\Phi(-1)\approx0.16$, and a further $\Phi(-1/2)-\Phi(-1)\approx0.15$ of samples give a finite estimate more than twice the true mean. Discarding boundary fits in a numerical study would therefore hide only part of the instability.

\subsection{Information at the boundary}
Why do repeated visits change the scale? At the extended model $(\theta,0)$ with fixed $\theta>0$ and unit windows, visits are independent censored exponential records. Let $q=1-e^{-\theta}$,
\[
 \bar t_\theta=\frac{\int_0^1te^{-\theta t}dt}{\int_0^1e^{-\theta t}dt},\qquad
 I_1(\theta)=\theta\int_0^1(t-\bar t_\theta)^2e^{-\theta t}dt .
\]
\begin{proposition}[Efficient boundary information]\label{prop:info}
The per-site Fisher information for $r$ at $r=0$, after eliminating $\theta$, is
\begin{equation}\label{eq:info}
 I_J(\theta)=JI_1(\theta)+\binom J2\frac{q^2}{\theta^2}.
\end{equation}
Under the boundary model with fixed $\theta>0$, $U_J/\sqrt{mI_J(\theta)}\Rightarrow N(0,1)$, also with a consistent plug-in for $\theta$. As $\theta\downarrow0$, $I_1(\theta)\sim\theta/12$ while the second term tends to $\binom J2$.
\end{proposition}
The timing term is of the order of the detection probability, whereas the pair term is of order one. This is the source of the different scales. A normal approximation based on \eqref{eq:info} is nevertheless not valid at every rare-detection scale, because the pair term can be carried by finitely many double detections.

\subsection{Repeated visits: a Poisson transition at the scale \texorpdfstring{$mp^2$}{m p squared}}
Let $J\geq2$ be fixed and $C_J=\binom J2$. Write $(\theta_*,U_*)$ for $(\widehat\theta_0,U_J)$ with exact times and $(\widehat\theta_g,U_J^g)$ with fixed $K\geq2$ bins. Statistics can be assigned arbitrary values on exceptional samples without a defined score, whose probability vanishes under the following assumptions.

\begin{theorem}[Rare detection, repeated visits]\label{thm:rare}
Suppose $m\rho_m\to\infty$. If $m\rho_m^2\to c\in(0,\infty)$, then
\begin{equation}\label{eq:pois}
 \theta_*U_*\Rightarrow Z-a,\qquad Z\sim\Pois(b),\quad a=cC_J\lambda^2,\quad b=cC_J\lambda(\lambda+1).
\end{equation}
Moreover
\begin{equation}\label{eq:transition}
 \Prob(\mathcal B_m)\to\begin{cases}1,&m\rho_m^2\to0,\\0,&m\rho_m^2\to\infty.\end{cases}
\end{equation}
\end{theorem}

Repeated detections occur at the same order as pairs of independent rare events. At criticality their expected count tends to $b$ under the true model and $a$ under the fitted independence boundary. The difference $b-a=cC_J\lambda$ is the signal. The following result controls the full likelihood, including possible competing maxima away from zero.
\begin{theorem}[Global critical limit]\label{thm:global}
Under the critical assumptions of Theorem~\ref{thm:rare}, for exact or equal-bin records, let $(\widehat\theta,\widehat r)$ be any extended global maximizer, $\widehat\eta=\widehat r/\widehat\theta=1/\widehat\lambda$ and $W=2(\ell_{\max}-\ell_0)$. Then, jointly,
\begin{equation}\label{eq:global}
 \Big(\frac{\widehat\theta}{\rho_m},\widehat\eta,\frac{\widehat r}{\rho_m},W\Big)\Rightarrow
 \big(\lambda,H_Z,\lambda H_Z,2\{Z\log(1+H_Z)-aH_Z\}\big),\qquad H_Z=(Z/a-1)_+,
\end{equation}
with $Z,a,b$ as in \eqref{eq:pois}. Thus $\widehat\lambda\Rightarrow1/H_Z$ on the extended positive line. Moreover $\Prob(\mathcal B_m\,\triangle\,\{U_*\leq0,D>0\})\to0$, and if $a$ is not an integer, $\Prob(\mathcal B_m)\to\Prob(Z<a)$.
\end{theorem}

For the profile argument write $h=r/\theta_*$ and $g_z(x)=z\log(1+x)-ax$. Appendix~\ref{app:proofs} shows that $\mathcal L(h\theta_*)-\ell_0=g_P(h)+\op(1)$ with two derivatives on bounded intervals. A separate tail bound allows maximization over all $h\geq0$. The variable $h$ agrees with inverse abundance only when the fitted intercept equals $\theta_*$. Corollary~\ref{cor:set} below addresses the profile under the actual constraint $r=\eta\theta$.

At integer $a$, the event $Z=a$ has positive probability. The sign of the limiting score on that event requires a second-order calculation.
\begin{theorem}[Integer threshold]\label{thm:tie}
Let $a_m=m\rho_m^2C_J\lambda^2\to a\in(0,\infty)$ and $\omega_K^2=cJ\lambda^3\{(J-1)^2+\sigma_K^2\}$. Under the assumptions of Theorem~\ref{thm:global},
\begin{equation}\label{eq:tiejoint}
 \Big(P,\ \frac{\theta_*U_*-P+a_m}{\sqrt{\rho_m}}\Big)\Rightarrow(Z,V),\qquad V\sim N(0,\omega_K^2),\ V\perp Z.
\end{equation}
If $a$ is an integer and $(a_m-a)/\sqrt{\rho_m}\to\kappa\in[-\infty,\infty]$, then
\begin{equation}\label{eq:tieprob}
 \Prob(\mathcal B_m)\to\Prob(Z<a)+\Prob(Z=a)\Phi(\kappa/\omega_K).
\end{equation}
\end{theorem}

An exact critical sequence $m\rho_m^2=c$ splits the atom in half. With drift, the splitting probability depends on $K$ through $\omega_K$. For other integer sequences a limit need not exist unless the normalized drift converges.

\begin{corollary}[Profile in inverse abundance and likelihood sets]\label{cor:set}
Under Theorem~\ref{thm:global}, let $\mathcal R_m(\eta)=\sup_{\theta>0}\ell(\theta,\eta\theta)-\ell_0$ for $\eta\geq0$. For each finite $L>0$,
\[
 \sup_{0\leq\eta\leq L}|\mathcal R_m(\eta)-g_P(\eta)|\ \xrightarrow{\mathbb P}\ 0.
\]
Let $\eta_0=1/\lambda$, $W_Z=2g_Z(H_Z)$ and $R_Z=W_Z-2g_Z(\eta_0)$. For a positive cutoff $d$ with $\Prob(W_Z=d)=\Prob(R_Z=d)=0$,
\begin{align*}
 \Prob(\mathcal C_d\text{ is unbounded above})&\longrightarrow\Prob(W_Z<d),\\
 \Prob(\lambda\in\mathcal C_d)&\longrightarrow\Prob(R_Z\leq d).
\end{align*}
\end{corollary}
Since $a(1+\eta_0)=b$, $g_Z$ is the log likelihood ratio for a Poisson count with mean $a(1+\eta)$ relative to mean $a$. At $J=2$, $\lambda=1$ and $c=2$, the limiting probability of an infinite MLE under zero drift is $0.165$. With $d=3.84$ the probability of an unbounded set is $0.785$. A finite point estimate is a much weaker design requirement than a finite upper limit.

\subsection{Implications for survey design}\label{sec:design}
For fixed $\lambda$ the critical orders of the number of sites are $p^{-3}$ for one visit and $p^{-2}$ for repeated visits. A vanishing boundary probability requires going beyond the critical scale in these regimes. For one visit ten bins retain $99\%$ of the squared standardized shift of exact observations. With repeated visits the first-order profile is insensitive to bin width for fixed $K\geq2$, though the second-order tie probability can change. With total visits $mJ$ held fixed, the leading signal is proportional to $(mJ)(J-1)p^2/2$ for fixed choices of $J$. These comparisons do not address increasing $J$, travel costs or changes in detection with survey length.

\section{Which assumptions identify abundance?}\label{sec:ident}
\subsection{Timing and between-visit dependence}
Consider the general model \eqref{eq:pgf} with Poisson abundance, $\varphi(s)=e^{-\lambda(1-s)}$, and let $F_j=1-w_j$ be the individual detection-time distribution on visit $j$, which may be any distribution function, with atoms allowed. Let $\tau$ be a common duration, $S_j(t)=\Prob(T_j>t)$ and $S_{jk}(t,u)=\Prob(T_j>t,T_k>u)$.

\begin{proposition}[Identification under \eqref{eq:pgf}]\label{prop:ident}
(a) With one visit and $0<S(\tau)<1$, the law of the record on $[0,\tau]$ depends on $(\lambda,F)$ only through $\lambda F(t)$, $0\leq t\leq\tau$. If no parametric restriction is placed on $F$, the set of mean abundances compatible with this law is $[-\log S(\tau),\infty)$.\\
(b) With two or more visits, for any $j\neq k$ and $t,u$ with $F_j(t)F_k(u)>0$,
\begin{equation}\label{eq:identity}
 \frac1\lambda=\frac{\log\{S_{jk}(t,u)/[S_j(t)S_k(u)]\}}{\log S_j(t)\,\log S_k(u)} .
\end{equation}
Hence $\lambda$ is identified whatever the detection-time distributions are, provided visits are conditionally independent given abundance.
\end{proposition}

For grouped times these identities apply at the recorded cutpoints. We include the argument for completeness because the association identity, also used in \citet{companion}, supplies a useful benchmark for the boundary problem. For two visits write $\widehat S_j$ for the proportion without a detection on visit $j$ and $\widehat S_{12}$ for the proportion without either detection. When the logarithms exist and the denominator is positive, the plug-in estimate is
\begin{equation}\label{eq:pairest}
 \widetilde\lambda=\frac{\log\widehat S_1\log\widehat S_2}{\log\{\widehat S_{12}/(\widehat S_1\widehat S_2)\}},
\end{equation}

Let $D_1,D_2$ denote marginal detection counts and let $P$ count the sites detected twice. The restrictions on the two individual probabilities $p_1,p_2$ determine the appropriate threshold.

\begin{proposition}[Independence and binary margins]\label{prop:hetbound}
Assume Poisson abundance and the individual and visit independence in \eqref{eq:pgf}.
\begin{enumerate}
\item[(a)] If $\lambda\to\infty$ and $\lambda F_j(t)\to\Lambda_j(t)<\infty$ at all cutpoints under consideration, the limiting joint survival is $\prod_j\exp\{-\Lambda_j(t_j)\}$. Conversely, if the limiting visits are independent and at least two visits have a cutpoint with limiting marginal survival in $(0,1)$, then $\lambda\to\infty$.
\item[(b)] Consider only the two binary records with $0<D_j<m$ for each visit. If $(p_1,p_2)$ varies freely in $(0,1]^2$, the binary MLE is finite precisely when $P>D_1D_2/m$. It then equals \eqref{eq:pairest}.
\item[(c)] If $p_1=p_2\in(0,1]$, put $\bar q=(D_1+D_2)/(2m)$. A finite binary MLE exists precisely when $P>m\bar q^2$. It is obtained from \eqref{eq:pairest} by replacing both marginal survivals with $1-\bar q$ and keeping $\widehat S_{12}$ unchanged.
\end{enumerate}
When the corresponding strict inequality fails in (b) or (c), every maximizing sequence has $\lambda\to\infty$.
\end{proposition}
The thresholds differ by $(D_1-D_2)^2/(4m)$. If $m=100$, $D_1=20$, $D_2=60$ and $P=14$, the free-margin estimate is finite but the common-margin one is infinite. If probabilities of one are excluded, a fitted $p_j=1$ is a further boundary. Samples with a zero or full margin require separate treatment. Neither binary rule decides the full TTD likelihood.

\paragraph{Partial sharing between visits.}
Let $N_j=U+V_j$, where $U,V_1,V_2$ are independent Poisson variables with means $\xi\lambda,(1-\xi)\lambda,(1-\xi)\lambda$. Each visit has mean $\lambda$. With independent detection of shared individuals on the two visits, multiplication of the three generating functions gives
\[
 S_{12}=\exp\{-\lambda(p_1+p_2-\xi p_1p_2)\},\qquad
 \log\{S_{12}/(S_1S_2)\}=\xi\lambda p_1p_2 .
\]
Thus the closed-model pair estimate converges to $\lambda/\xi$ when $\xi>0$ and both detection probabilities are positive. At $\xi=0$ the visits are independent despite finite visit-specific means. This example violates closure in Proposition~\ref{prop:hetbound}. Independent availability redrawn for each individual from a fixed population can instead be absorbed into $p_j$.

\subsection{Misspecified detection with one visit}
Let the true species-level survival on $[0,\tau]$ for one visit be $S_0$, with continuous nonnegative hazard $h_0$, $S_0(0)=1$ and $0<S_0(\tau)<1$. Interpret a population target as a maximizer of the expected log likelihood, a Kullback--Leibler projection when attained \citep{white}, and let $Q_0$ be the distribution on $[0,\tau]$ with density proportional to $S_0$.

\begin{theorem}[Population boundary]\label{thm:mis}
The exact-time population target is finite and unique if and only if $\Cov_{Q_0}\{t,h_0(t)\}<0$. Otherwise the unique extended target has $r=0$ and $\theta=\E_0\delta/\E_0X$. For strictly positive covariance the probability of an infinite abundance fit tends to one. For strictly negative covariance it tends to zero.
\end{theorem}

A nonconstant increasing hazard gives positive covariance. For example, an individual Weibull distribution with shape $k>1$ and scale $1/r_0$ under Poisson abundance gives an increasing species hazard throughout the survey if $(r_0\tau)^k\leq(k-1)/k$. A nonconstant decreasing hazard gives a finite target but need not give the true abundance. In Table~\ref{tab:hetpop}, gamma-distributed individual rates with shape one give targets of only 53--66\% of the true mean. Heterogeneous detection also affects occupancy inference \citep{royle06,pri22}.

\subsection{Overdispersed abundance moves the boundary}
A natural remedy for site heterogeneity is a negative binomial abundance distribution with mean $\lambda$ and size $k$, $\varphi(s)=\{1+\lambda(1-s)/k\}^{-k}$, combined with exponential detection.

\begin{proposition}[Negative binomial boundary]\label{prop:nb}
Under negative binomial abundance with fixed $k$ and exponential detection, let $r\to0$ and $\lambda\to\infty$ with $\lambda r\to\theta>0$. Then the joint survival function of the $J$ first-detection times converges to $(1+\theta\sum_jt_j/k)^{-k}$, the law of visits that are conditionally independent exponential records with a site-specific rate drawn from a gamma distribution with mean $\theta$ and shape $k$.
\end{proposition}

Consequently, positive association alone cannot exclude infinite abundance when a negative binomial size parameter remains finite. We evaluate this frailty limit directly in Section~\ref{sec:field}.

\subsection{Alternative detection distributions}\label{sec:het}
In the application, P-E denotes Poisson abundance with exponential detection. We use the following alternatives to examine the concentration of first encounters near the start of a survey. They are motivated by removal and time-of-detection models \citep{farn,alldredge}.
\begin{itemize}
\item In P-A, an individual is detected immediately with probability $c$ and otherwise at exponential rate $r$. The first interval is $[0,\Delta]$, with survival at its left limit equal to one. For $t\geq0$, $w(t)=(1-c)e^{-rt}$.
\item In P-M, on each visit each individual independently draws one of two rates. Its survival is $w(t)=ce^{-r_1t}+(1-c)e^{-rt}$ with $r_1>r$. P-Mv allows $c$ to differ by visit. P-A is the grouped-data limit as $r_1\to\infty$.
\item In P-Mp the class persists across visits. Write $s=\sum_j t_j$. The survival is $\exp[-\lambda\{1-ce^{-r_1s}-(1-c)e^{-rs}\}]$. Class sharing requires this joint survival in the inclusion--exclusion formula, since the product of marginal mixtures in \eqref{eq:pgf} would redraw the class.
\item In P-W, $w(t)=\exp\{-(t/b)^k\}$ with a common scale $b$ and shape $k$ across visits. This three-parameter model including abundance allows early or delayed detection. NB-E and NB-M replace Poisson abundance in P-E and P-M by negative binomial abundance.
\end{itemize}

\begin{proposition}[Two-state boundary for grouped observations]\label{prop:pm}
In P-M with fixed positive bin width, every infinite-abundance limit with positive marginal survival at the end of the first bin has independent visits with common marginal survival $\exp\{-H(t)\}$ at positive cutpoints, where
\[
 H(t)=\theta t+\alpha(1-e^{-ut}),\qquad
 \theta,\alpha\geq0,\quad 0<u\leq\infty .
\]
For $u=\infty$ the second term equals $\alpha$ at every positive cutpoint. Conversely every such law is a limit. If the sample contains a detection after the first bin, the profiled log likelihood at abundance $v$ converges as $v\to\infty$ to the supremum over this independent family.
\end{proposition}

This result gives a direct numerical comparison with arbitrarily large abundance in P-M. It does not guarantee that a finite-abundance optimum has two distinct finite positive rates. A fitted fast rate can approach the arrival limit. For NB-M at fixed size $k$, the same scaling gives a candidate boundary $(1+\sum_jH(t_j)/k)^{-k}$ by the negative binomial generating function.

\section{Simulation studies}\label{sec:sim}
\subsection{One visit}\label{sec:sim1}
The main design crossed $m\in\{100,385,1000\}$, $\lambda\in\{1,3\}$ and $p\in\{0.05,0.1,0.2,0.3,0.5,0.7\}$. Four additional designs set $\lambda=1$ and $\rho=(12/m)^{1/3}$ to follow Theorem~\ref{thm:rare1}. Each of the 40 settings used 10{,}000 data sets, and the same records supplied exact times, two bins and ten bins (NumPy default generator, seed 13570). For each site we generated a standard exponential variable $V$. If $V<\lambda p$ we recorded $-\log(1-V/\lambda)/\rho$, otherwise the site was censored at one. This inversion of \eqref{eq:model} avoids truncating the Poisson distribution. We applied the sign criteria of Theorems~\ref{thm:exact} and \ref{thm:bins} directly. The largest Monte Carlo standard error of a reported proportion is 0.005.

\begin{figure}[htbp]
\centering
\includegraphics[width=.9\linewidth]{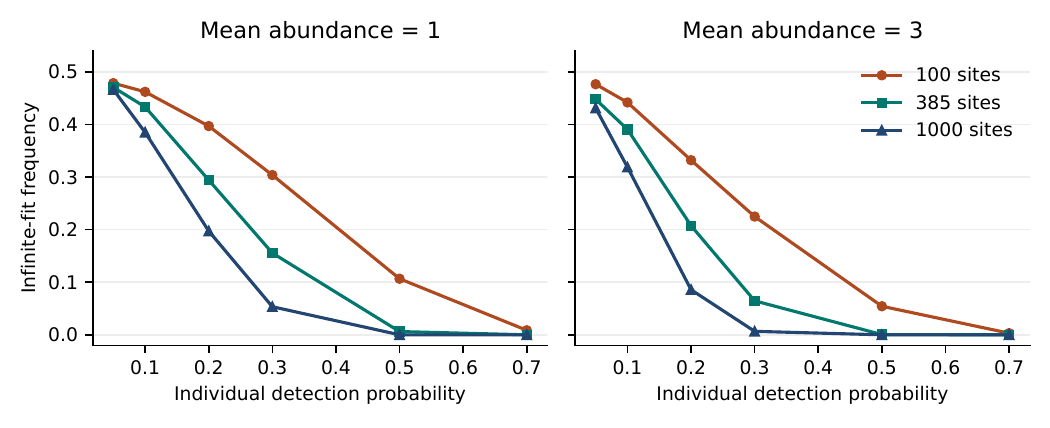}
\caption{Single-visit frequency of an infinite abundance fit for exact times. Points are Monte Carlo proportions from 10{,}000 data sets. Lines join simulated settings.}\label{fig:freq}
\end{figure}

Figure~\ref{fig:freq} shows a sharp decrease in boundary frequency as detection improves. At $m=385$ and $\lambda=1$, increasing $p$ from 0.1 to 0.5 reduced the frequency from 0.4332 to 0.0062 for exact times (Table~\ref{tab:sim1}). Along the sequence with $m\rho^3=12$ the exact-time frequency declined only from 0.1941 to 0.1674 over a 64-fold increase in sites, as Theorem~\ref{thm:rare1} predicts. Convergence is gradual, and at 32{,}000 sites the two-bin frequency was 0.2066 against a limit of 0.1932. At $m=100$, $\lambda=1$ and $p=0.05$, two-bin samples had no detections in 0.67\% of replicates and detections only in bin zero in 8.26\%, so the exceptional cases of Theorem~\ref{thm:bins} matter in small samples. In the main design the limit \eqref{eq:limit1} differed from the simulated frequency by at most 0.094, with the largest errors at $m=100$ and moderate detection (Appendix Table~\ref{tab:approx}). We would use direct simulation for planning.

For 2,000 additional samples per setting at $\lambda=1$ we evaluated coverage by profiling the rate at the true abundance (seed 24680, cutoff $\chi^2_{1,0.95}\simeq3.84$). At $m=385$ and $p=0.2$ the exact-time MLE was infinite in $29.2\%$ of samples. The likelihood set was unbounded above in $92.75\%$ and covered the truth in $97.25\%$. The analogous ten-bin percentages were 29.3, 92.3 and 97.3 (Table~\ref{tab:cover}). Coverage alone gives an incomplete picture of precision.
\subsection{Repeated visits}\label{sec:sim2}
At the critical scale we set $\lambda=1$, $J\in\{2,3,5\}$, $m\in\{250,1000,4000\}$ and $\rho_m=\sqrt{c/m}$ with $c\in\{0.5,2\}$, with 4{,}000 data sets per setting (72{,}000 in total, seed 20261213). At each site we drew one Poisson abundance and then independent exponential first-detection times for the visits, censored at one. For each data set we computed $U_J$ and $P$. Two frequencies bracket the frequency of global boundary fits without optimization: $F_+$, the frequency of $U_J\leq0$, is an upper bound by Theorem~\ref{thm:score}, and $F_-$, the frequency of $U_J\leq0$ with $P=0$, is a lower bound by Theorem~\ref{thm:exact}. The Monte Carlo standard error is at most 0.0079.

We also searched the exact-time profile for 200 samples per $(J,c)$ at $m=4000$ (seed 20261214). A concave upper bound gave a finite search endpoint for all 1,200 fits (Appendix~\ref{app:num}). We refined local peaks on a logarithmic grid of 45 positive rates and checked samples with $P>0$ and $U_J\leq0$ on an additional 400-point grid. We evaluated the constrained likelihood at $\lambda=1$ by optimizing in the log rate. Numerical classifications agreed with the score in all 1,200 samples. Table~\ref{tab:sim2} gives the larger score experiment. Table~\ref{tab:lr} compares the fitted profiles with the probability limits.

\begin{table}[!htbp]\centering\small
\caption{Repeated visits with $\lambda=1$ and $m=4000$. Each empirical column uses 200 samples per row. The three events are an infinite estimate, an unbounded likelihood set and coverage of the true abundance at cutoff 3.84. Limits use Theorems~\ref{thm:global}--\ref{thm:tie} and Corollary~\ref{cor:set}.}\label{tab:lr}
\begin{tabular}{rr rr rr rr}
\toprule
&&\multicolumn{2}{c}{Infinite MLE}&\multicolumn{2}{c}{Unbounded set}&\multicolumn{2}{c}{Coverage}\\
\cmidrule(lr){3-4}\cmidrule(lr){5-6}\cmidrule(lr){7-8}
$J$ & $c$ & Empirical & Limit & Empirical & Limit & Empirical & Limit\\\midrule
2 & 0.5 & 0.3650 & 0.3679 & 0.9050 & 0.9197 & 0.9850 & 0.9810 \\
2 & 2.0 & 0.1550 & 0.1648 & 0.7800 & 0.7851 & 0.9500 & 0.9603 \\
3 & 0.5 & 0.2200 & 0.1991 & 0.7950 & 0.8153 & 0.9950 & 0.9665 \\
3 & 2.0 & 0.0400 & 0.0331 & 0.4950 & 0.4616 & 0.9650 & 0.9584 \\
5 & 0.5 & 0.0600 & 0.0482 & 0.5450 & 0.4579 & 0.9400 & 0.9437 \\
5 & 2.0 & 0.0000 & 0.0003 & 0.0550 & 0.0432 & 0.9400 & 0.9506 \\
\bottomrule\end{tabular}\end{table}
For $J=2$ and $c=2$, only $15.5\%$ of samples gave an infinite MLE, while $78.0\%$ gave an unbounded likelihood set. The largest discrepancy for the latter event was at $J=5,c=0.5$ (0.545 versus 0.458). With 200 samples the maximum Monte Carlo standard error is 0.0354. The table is a check of the different scales of the probabilities, not a calibration of small-sample intervals.

\subsection{Resolving an integer threshold}
For exact times with $J=2$, $\lambda=1$ and $m\rho^2=2$, the proportions of nonpositive scores conditional on $P=2$ were 0.283, 0.310, 0.383 and 0.416 at $m=4000$, 16,000, 64,000 and 256,000 (seed 99). The limiting proportion is $1/2$. The $O_{\mathbb P}(\rho)$ remainder in the score expansion becomes $O_{\mathbb P}(m^{-1/4})$ after normalization, so convergence can be slow.

\begin{figure}[htbp]\centering
\includegraphics[width=.98\linewidth]{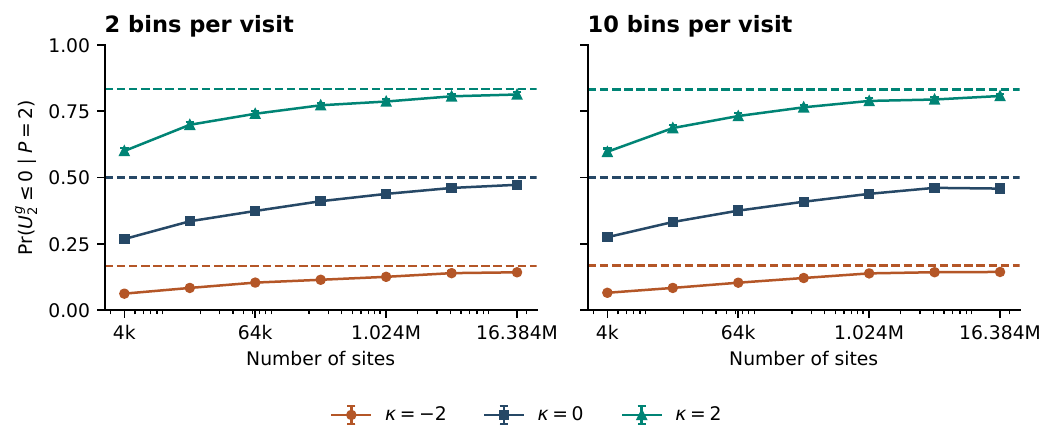}
\caption{The integer threshold at $a=2$. Points give the proportion of nonpositive grouped scores among samples with exactly two pairs. Bars are 1.96 conditional Monte Carlo standard errors. Dashed lines show the limits $\Phi(\kappa/\omega_K)$, in order from bottom to top for $\kappa=-2,0,2$.}\label{fig:tie}
\end{figure}

To isolate the drift effect we solved $m\rho^2=2+\kappa\sqrt{\rho}$ for $\kappa=-2,0,2$. For each of seven site counts $4000\cdot4^j$, $j=0,\ldots,6$, and $K=2,10$, we drew 50,000 samples directly from the grouped multinomial distribution (seed 8842). Combining cells with the same detection count and sum of lower endpoints avoids generating individual sites. These 2.1 million samples measure the score event, which is asymptotically equivalent to the boundary event. At the largest size and $K=10$ the conditional frequencies were 0.144, 0.458 and 0.807, against limits 0.168, 0.500 and 0.832 (Figure~\ref{fig:tie}). The three sequences have the same first-order Poisson limit.

\subsection{Upper tails under heterogeneous detection}\label{sec:simhet}
We simulated two visits at each of 385 sites, with ten one-minute bins per visit. Four scenarios approximate the field fits in Section~\ref{sec:field}. We used the homogeneous model ($\lambda=0.6$, $r=0.035$ per minute, close to the Tufted Titmouse fit), the arrival model ($\lambda=0.256$, $c=0.145$, $r=0.030$, Golden-winged Warbler), and the two-state model for a rare species ($\lambda=0.905$, $c=0.076$, $r_1=1.43$, $r=0.012$, Tufted Titmouse) and a common one ($\lambda=4.69$, $c=0.20$, $r_1=1.26$, $r=0.0146$, Red-eyed Vireo). Each scenario used 1{,}000 data sets (seeds 20261218 to 20261221). For each data set we fitted the homogeneous model to visit 1 alone and to both visits, fitted the two-state model to both visits, and computed the pair estimator \eqref{eq:pairest}. We classified fitted means at least $10^4$ as numerical boundary flags. For these simulations we used the profile at $10^6$ as a numerical proxy for the limiting likelihood. We used the likelihood-ratio cutoff 3.84 throughout. The coverage reported here pertains to always fitting P-M. It does not assess coverage after selecting a model.

\begin{table}[!htbp]\centering\small
\caption{Sampling distribution of $\widehat\lambda/\lambda$ for paired P-M fits. Quantiles retain boundary flags as $+\infty$. Mean and maximum use unflagged fits only. The last three columns give percentages of flagged fits, sets without an upper limit and sets covering the true mean.}\label{tab:tails}
\setlength{\tabcolsep}{4pt}
\begin{tabular}{lrrrrrrrr}
\toprule
Truth & Median & 90th & 99th & Mean & Max. & Flag & Unb. & Cover\\\midrule
Homogeneous & 1.040 & 1.403 & 2.030 & 1.080 & 2.57 & 0.0 & 0.1 & 95.6 \\
Arrival & 1.008 & 1.398 & 2.064 & 1.063 & 3.66 & 0.0 & 0.3 & 94.9 \\
Two-state, rare & 1.027 & 2.052 & 5.981 & 2.274 & 981.76 & 0.3 & 18.7 & 94.0 \\
Two-state, common & 1.026 & 1.596 & 2.534 & 1.130 & 15.20 & 0.2 & 6.5 & 96.0 \\
\bottomrule\end{tabular}\end{table}

Under the heterogeneous scenarios the single-visit P-E median was 20--40\% of the true mean. The paired P-E median was 53--83\% (Table~\ref{tab:simhet}). P-M medians were close to one, but the upper tail could be long (Table~\ref{tab:tails}). In the rare two-state scenario, one unflagged estimate reached 888.49 for a true mean of 0.905. Even after excluding three flagged estimates, the mean ratio was 2.274. The conditional mean depends on the numerical threshold. A genuine positive probability of an infinite estimate precludes a finite unconditional mean.

\FloatBarrier
\section{Paired bird surveys in Pennsylvania}\label{sec:field}
\subsection{Survey records and estimation}
The archive of \citet{data} contains first-detection times and counts for 385 point-count locations in the Pocono Mountains of Pennsylvania, each surveyed twice for ten minutes in 2019. We analyze the eight species reported by \citet{strebel}. Time code 10 denotes no detection. Codes 1--9 and 9.9 are assigned to the corresponding one-minute bins. For Golden-winged Warbler, one record on visit 1 and two on visit 2 have a count of one but time code 10, so each may be a record with a missing time or a detection in the final minute. The primary analysis keeps them as nondetections. We also drop them or recode them to the final minute. No other selected species has such records. The counts are not used by any time-to-detection likelihood below. We use them only for a same-site comparison in Section~\ref{sec:checks}. Unlike the original analysis, which used Bayesian fitting, all fits here are maximum likelihood fits with one-minute bins, so numerical agreement with its posterior summaries is not a validation criterion.

For the paired data we fit the eight models of Section~\ref{sec:het} to the $11\times11$ table of ordered records. We use 12 starting points for the main mixture fits, followed by quasi-Newton refinement. For P-M we compare the fitted log likelihood with the independent boundary in Proposition~\ref{prop:pm} by optimizing directly over $(\theta,\alpha,u)$ and report twice the difference as $W_{\rm M}$. This changes the gain by less than 0.0003 relative to profiling at $10^6$ for every species. The two-state model is a working model for sensitivity analysis. We compare it with a three-parameter Weibull model even when another specification has smaller AIC. Appendix~\ref{app:num} describes fitting at singular boundaries.

\subsection{Finite estimates and model adequacy}
All 16 single-visit samples had positive exposure gaps. All eight paired grouped scores were positive. Thus the homogeneous estimates were finite for both designs (Table~\ref{tab:diag}). For Golden-winged Warbler (GWWA), recoding two ambiguous observations on visit 2 reduced the single-visit gain from 6.37 to 3.71, crossing the 3.84 threshold for an upper limit while leaving the MLE finite (Table~\ref{tab:gwwa}). In the paired analysis the homogeneous gain remained above 44 across codings. The P-M estimate changed from 0.256 to 0.246 when all three records were assigned to the last minute.

For each visit we pooled times into minute 1, minute 2, minutes 3--4, minutes 5--10 and nondetection. We applied a Pearson statistic to the 25 paired classes, combining all cells with fitted expectations below two into a single cell. Each bootstrap sample was drawn from the fitted full table, refitted and pooled again. We used $(1+R)/(3001)$ with $R$ the number of bootstrap statistics at least as large as the observed value in 3,000 trials per species and model. These checks assess each specified model without adjusting for model selection.

P-E predicted too few detections in the first minute and too many sites with two detections in every species. No P-E bootstrap statistic exceeded or equalled the observed value. The P-M bootstrap $p$-values ranged from 0.064 to 0.571 (Table~\ref{tab:gof}). For White-breasted Nuthatch (WBNU), the smallest value, 191 of 3,000 refits exceeded or equalled the observed statistic. The Monte Carlo standard error is about 0.0045. Failing to reject P-M on these coarse cells leaves room for alternative timing distributions.

\begin{table}[!htbp]\centering\small
\caption{First-minute detections across visits ($B_1$), sites detected twice ($P$) and refitted Pearson tests. For every P-E fit $p=1/3001$. P-M bootstrap probabilities are shown in the last column. Species codes follow the field archive.}\label{tab:gof}
\begin{tabular}{lrrrrrrrrr}
\toprule
&\multicolumn{3}{c}{$B_1$}&\multicolumn{3}{c}{$P$}&P-E&\multicolumn{2}{c}{P-M}\\
\cmidrule(lr){2-4}\cmidrule(lr){5-7}\cmidrule(lr){9-10}
Species & Obs. & P-E & P-M & Obs. & P-E & P-M & $X^2$ & $X^2$ & $p$\\\midrule
CHSP & 21 & 7.6 & 21.1 & 7 & 9.4 & 7.2 & 31.8 & 6.3 & 0.319 \\
COYE & 93 & 37.0 & 91.4 & 55 & 74.9 & 56.1 & 168.8 & 21.3 & 0.143 \\
GWWA & 33 & 10.2 & 33.0 & 15 & 19.1 & 14.5 & 60.5 & 8.0 & 0.279 \\
OVEN & 595 & 538.8 & 594.4 & 351 & 376.7 & 354.2 & 222.1 & 13.8 & 0.195 \\
REVI & 403 & 236.1 & 397.8 & 235 & 314.2 & 237.5 & 845.9 & 23.5 & 0.211 \\
TUTI & 47 & 15.4 & 46.4 & 17 & 24.0 & 17.1 & 89.6 & 13.8 & 0.080 \\
WBNU & 36 & 17.3 & 35.2 & 21 & 27.8 & 20.9 & 54.8 & 14.8 & 0.064 \\
WOTH & 38 & 8.8 & 38.0 & 9 & 16.5 & 9.2 & 138.2 & 2.5 & 0.571 \\
\bottomrule\end{tabular}
\par\smallskip
\begin{minipage}{.96\linewidth}\footnotesize
Chipping Sparrow (CHSP), Common Yellowthroat (COYE), Golden-winged Warbler (GWWA), Ovenbird (OVEN), Red-eyed Vireo (REVI), Tufted Titmouse (TUTI), White-breasted Nuthatch (WBNU) and Wood Thrush (WOTH).
\end{minipage}
\end{table}

\subsection{How sensitive is the abundance estimate?}\label{sec:checks}
P-W had lower AIC than P-M for seven species, with differences below one unit for two of them. Across all eight candidates, P-W had the smallest AIC for five species, P-Mv for two and P-A for GWWA (Table~\ref{tab:aic}). The P-W estimates differed from P-M by at most $4.3\%$ of the P-M estimate. Thus the sharp departure from the exponential model is compatible with both a smooth change in detection hazard and a discrete mixture of individual rates. The data provide limited grounds for assigning a specific behavioral interpretation to the mixture components.

\begin{table}[!htbp]\centering\small\setlength{\tabcolsep}{4pt}
\caption{Akaike information criterion (AIC) differences from the smallest value in each row, using nominal parameter counts. The last two columns give fitted mean abundance under Weibull and two-state detection. All NB-E fits approached the frailty limit. Differences near a singularity are descriptive.}\label{tab:aic}
\begin{tabular}{lrrrrrrrrrr}
\toprule
Species & P-E & NB-E & P-A & P-Mp & P-M & P-Mv & NB-M & P-W & $\hat\lambda_{\rm W}$ & $\hat\lambda_{\rm M}$\\\midrule
CHSP & 20.4 & 22.0 & 1.6 & 20.7 & 2.2 & 4.2 & 4.2 & 0.0 & 0.544 & 0.522 \\
COYE & 104.8 & 92.0 & 6.6 & 84.1 & 6.0 & 6.1 & 8.0 & 0.0 & 0.784 & 0.763 \\
GWWA & 46.2 & 44.4 & 0.0 & 43.7 & 2.0 & 4.0 & 4.0 & 8.8 & 0.261 & 0.256 \\
OVEN & 155.8 & 41.4 & 23.8 & 45.6 & 3.0 & 4.6 & 0.9 & 0.0 & 4.113 & 4.151 \\
REVI & 440.2 & 279.2 & 53.1 & 215.9 & 6.6 & 6.2 & 7.1 & 0.0 & 4.592 & 4.688 \\
TUTI & 60.0 & 58.7 & 3.3 & 43.4 & 0.6 & 0.0 & 2.1 & 0.2 & 0.921 & 0.905 \\
WBNU & 34.2 & 35.9 & 15.5 & 33.2 & 3.9 & 0.0 & 5.9 & 3.3 & 0.874 & 0.900 \\
WOTH & 87.5 & 85.8 & 0.7 & 80.1 & 2.7 & 4.6 & 4.7 & 0.0 & 0.288 & 0.280 \\
\bottomrule\end{tabular}\end{table}

For NB-E the optimized frailty log likelihood and the largest value found in the finite-parameter search agreed to within $10^{-6}$ in each species. NB-M behaved differently. For Ovenbird (OVEN), the fitted mean was about 98.3, with a log likelihood only 0.0055 above the fitted NB-M frailty limit. A large fitted abundance in this model is compatible with very weak upper support.

For P-M, $W_{\rm M}$ ranged from 6.90 to 49.15. All eight profile sets at cutoff 3.84 had finite upper endpoints. For Chipping Sparrow (CHSP), however, the upper endpoint was 2.53 at an estimate of 0.52. For comparison we calculated the free-margin estimator \eqref{eq:pairest} and a count moment estimator. Under independent binomial thinning given a shared Poisson abundance, $\E C_j=\lambda p_j$ and $\Cov(C_1,C_2)=\lambda p_1p_2$, giving $\lambda=\E C_1\E C_2/\Cov(C_1,C_2)$. The three estimates use the same sites and share assumptions. Agreement does not constitute external validation.
\begin{table}[!htbp]
\centering\small
\setlength{\tabcolsep}{4pt}\footnotesize
\caption{Estimates of mean abundance per point and uncertainty summaries. Single: homogeneous single-visit estimates for visits 1 and 2. P-E and P-M: paired homogeneous and two-state fits with profile limits (cutoff 3.84). Pair: estimator \eqref{eq:pairest} from detection and nondetection only. Count: count-covariance estimator. Pair and count intervals are 95\% site-bootstrap percentile intervals. $W_{\rm M}$ is twice the log likelihood gain over the P-M boundary.}\label{tab:est}
\begin{tabular}{lllllll}
\toprule
Species & Single & P-E & P-M & Pair & Count & $W_{\rm M}$\\
\midrule
CHSP & 0.09, 0.11 & 0.39 (0.22, 1.15) & 0.52 (0.26, 2.53) & 0.53 (0.26, 6.93) & 0.48 (0.23, 3.65) & 6.9 \\
COYE & 0.33, 0.34 & 0.62 (0.51, 0.77) & 0.76 (0.59, 1.06) & 0.78 (0.58, 1.08) & 0.78 (0.58, 1.10) & 49.1 \\
GWWA & 0.10, 0.13 & 0.21 (0.15, 0.32) & 0.26 (0.17, 0.43) & 0.25 (0.16, 0.42) & 0.24 (0.15, 0.40) & 32.6 \\
OVEN & 3.04, 3.01 & 4.07 (3.60, 4.60) & 4.15 (3.39, 5.42) & 4.35 (3.51, 6.87) & 10.70 (8.29, 14.83) & 43.4 \\
REVI & 1.40, 1.65 & 2.48 (2.20, 2.81) & 4.69 (3.21, 9.55) & 4.84 (3.22, 11.93) & 6.81 (4.85, 11.50) & 13.1 \\
TUTI & 0.19, 0.17 & 0.60 (0.41, 1.11) & 0.91 (0.52, 2.67) & 0.90 (0.52, 2.77) & 0.76 (0.43, 2.23) & 9.6 \\
WBNU & 0.25, 0.17 & 0.64 (0.44, 1.11) & 0.90 (0.55, 2.23) & 0.84 (0.53, 2.06) & 1.17 (0.65, 3.75) & 11.7 \\
WOTH & 0.07, 0.09 & 0.18 (0.13, 0.30) & 0.28 (0.17, 0.63) & 0.28 (0.17, 0.68) & 0.29 (0.16, 0.80) & 16.9 \\
\bottomrule
\end{tabular}
\end{table}

The clearest conflict is OVEN. P-M gives 4.15 with limits 3.39--5.42, while the count estimator gives 10.70 with limits 8.29--14.83. The count variance-to-mean ratio is 0.59 (Table~\ref{tab:pm}), well below the unit ratio expected under Poisson thinning. For arbitrary abundance with mean $\mu$ and variance $\sigma^2>0$, the same conditional thinning gives a count target $\mu^2/\sigma^2$, exceeding $\mu$ under underdispersion. The TTD estimate also depends on the Poisson assumption, so the discrepancy does not identify the true mean.

\FloatBarrier
\section{Discussion}\label{sec:disc}
A useful survey report separates existence, precision and model fit. The first can sometimes be resolved by counting repeated detections or comparing the mean time of detection with the mean time at risk. The second requires comparing the best likelihood with its infinite-abundance limit. The third requires checking predictions for both timing and association. In the Pennsylvania data all homogeneous estimates were finite, yet every paired fit overpredicted the number of sites detected twice.

The distinction between one and repeated visits is sharpest when detection is rare. In a single visit the time distribution conditional on a detection is tilted by order $p$ relative to exposure. Its squared signal accumulates over order $m\lambda p$ observations. With repeated visits the number of same-site pairs has expectation of order $mp^2$. At that scale a discrete Poisson experiment describes the profile. It also explains why a conventional likelihood cutoff need not give nominal coverage. When the independence prediction for the number of pairs is near an integer, planning based on the first-order limit alone can miss much of the boundary probability.

For practice, report the exposure gap or paired score, the gain $W$, and whether the likelihood set is bounded above. If a repeated-visit score is nonpositive and repeat detections occur, search the full profile. For binary comparisons, specify whether the two margins are free. Check the number of first-bin and paired detections under the model and repeat the fit under a plausible alternative time distribution. Very large estimates and failed upper limits should remain visible in simulation summaries. Medians and tail probabilities remain interpretable when averages are dominated by a few observations.

The exact finite-sample classification assumes Poisson abundance and common exponential detection rates. With persistent classes or overdispersed abundance the association can survive at infinite abundance. Conversely, partial population sharing can reduce association and inflate a closed-model pair estimate. These mechanisms limit biological conclusions from two visits alone. Our rare-detection limits keep both abundance and the number of visits fixed. Unequal bins, detection covariates and designs with increasing numbers of visits require separate analysis. The dependence of the critical law on $\lambda$ also makes an unrestricted plug-in calibration problematic when the data contain only a few repeated detections.

\section*{Data and code availability}
The unmodified case-study file of \citet{data} is distributed under CC BY 4.0 as \texttt{data/birds.csv}. The accompanying archive includes Python scripts, seeds, numerical outputs and instructions for the simulations, profile calculations, field fits and bootstrap checks. No new fieldwork was conducted.
\FloatBarrier

\clearpage
\appendix
\section{Proofs}\label{app:proofs}
\subsection{Existence and boundary scores (Section~\ref{sec:exist})}

\begin{proof}[Proof of Theorem~\ref{thm:exist}]
For a site with $d_i>0$, the likelihood is an average of $a^{d_i}e^{-aS_i}$ over $a=rN_i$, with the contribution at $a=0$ equal to zero. This function is bounded and its supremum over $a\geq r$ tends to zero as $r\to\infty$. All other site likelihoods have upper bounds that do not depend on the parameters. Hence every nonempty superlevel set of the joint likelihood has $r$ bounded above. On $0\leq r\leq R$, $g_r(S_i)$ has a strictly positive lower bound, and \eqref{eq:stable} shows that $\ell\to-\infty$ as $\theta\to\infty$ uniformly in this range, because exponential decay dominates the polynomial. As $\theta\downarrow0$ the polynomial of a detected site has no constant term and tends to zero uniformly. These bounds give compact superlevel sets in the extended parameter space, which proves attainment.

For $r>0$, $\ell$ as a function of $\lambda$ is $-\lambda\sum_i(1-e^{-rS_i})$ plus $\sum_i\log\mathcal T_{d_i}(\lambda e^{-rS_i})$ plus a constant. The nonconstant Touchard polynomials have simple real nonpositive zeros. To see this, use $\mathcal T_1(z)=z$ and the recursion $\mathcal T_{d+1}(z)=z\{\mathcal T_d(z)+\mathcal T_d'(z)\}$. Suppose $\mathcal T_d$ has $d$ distinct nonpositive roots, including zero. Since $\mathcal T_d+\mathcal T_d'=e^{-z}(e^z\mathcal T_d)'$, Rolle's theorem gives a root of $\mathcal T_d+\mathcal T_d'$ strictly between successive roots of $\mathcal T_d$, and a further root below the smallest one because $e^z\mathcal T_d(z)\to0$ as $z\to-\infty$. These $d$ roots are negative, since $\mathcal T_d(0)+\mathcal T_d'(0)=\stir d1=1$. Hence $\mathcal T_{d+1}$ has $d+1$ distinct nonpositive roots. Consequently the logarithm of each nonconstant polynomial is strictly concave on the positive axis, being a sum of logarithms of positive linear factors, and with $D>0$ the log likelihood is strictly concave in the intercept. At $r=0$ strict concavity is immediate. Compactness and uniqueness give continuity of the profile and of its intercept optimizer in $r$. If the boundary is the only extended maximizer, compactness forces every maximizing sequence to converge to it, and $\lambda=\theta/r\to\infty$. With no detections all factors equal $\exp\{-\lambda(1-e^{-rS_i})\}$, and the supremum follows by letting $\lambda\downarrow0$ at fixed $r$.
\end{proof}

\begin{proof}[Proof of Theorem~\ref{thm:score} and of \eqref{eq:decomp}]
The Taylor expansion of $g_r(S)$ at zero is $S-rS^2/2+O(r^2)$. In the polynomial in \eqref{eq:stable}, the $k=d$ term is $\theta^de^{-drS}$, and the next term has coefficient $\stir d{d-1}=\binom d2$, read as zero for $d=0,1$. Therefore
\[
 \partial_r\log L_i(\theta,0)=\frac{\theta S_i^2}2-d_iS_i+\binom{d_i}2\frac1\theta .
\]
The intercept score vanishes at $\widehat\theta_0$, and its derivative in the intercept is strictly negative there. Smoothness of \eqref{eq:stable} near this point and the implicit function theorem give the profile derivative \eqref{eq:score}. A positive derivative yields an interior likelihood value larger than $\ell_0$, and Theorem~\ref{thm:exist} then applies. A negative derivative implies a strict local maximum at the boundary. Expanding $S_i^2=\sum_jX_{ij}^2+2\sum_{j<k}X_{ij}X_{ik}$ and $\binom{d_i}2=\sum_{j<k}\delta_{ij}\delta_{ik}$ and collecting terms gives \eqref{eq:decomp}.
\end{proof}

\begin{proof}[Proof of Theorem~\ref{thm:exact}]
When $P=0$ all $d_i\in\{0,1\}$ and \eqref{eq:stable} reduces to $L_i=\theta^{d_i}\exp\{-rd_iS_i-\theta g_r(S_i)\}$, so $\ell(\theta,r)=D\log\theta-rB-\theta A_r$. For each $r$ the intercept optimum is $D/A_r$ and
\[
 \mathcal L(r)=D\log D-D-D\log A_r-rB .
\]
Let $V_r$ have density proportional to $e^{-rv}\sum_i1\{v<S_i\}$ on $[0,\max_iS_i]$. Then $-\partial_r\log A_r=\E V_r$ and
\[
 \mathcal L'(r)=D\E V_r-B,\qquad \mathcal L''(r)=-D\Var(V_r)<0 .
\]
At $r=0$, $\E V_0=\sum_iS_i^2/(2A)$, so $\mathcal L'(0)=U_J$. For one visit $U_1=D\{\sum_iX_i^2/(2\sum_iX_i)\}-\sum_i\delta_iX_i=DG$. As $r\to\infty$, $A_r\sim m/r$ since every $S_i>0$ and $\mathcal L(r)\to-\infty$ because $B>0$. Strict concavity therefore gives a unique interior maximum when $U_J>0$ and a unique extended maximum at zero otherwise, including $U_J=0$. For fixed $r$, replacing $D/A_r$ by $\theta$ costs $D(z-1-\log z)$ with $z=\theta A_r/D$, so a maximizing sequence must have $z\to1$, which gives $\lambda r\to D/A$.
\end{proof}

\begin{proof}[Proof of Theorem~\ref{thm:bins}]
The function $x\mapsto\log\{1-\exp(-e^x)\}$ has derivative $z/(e^z-1)$ at $z=e^x$, which is strictly decreasing in $x$, and $-e^x$ is strictly concave. With an event after bin zero, at least two distinct bin indices are exposed, so \eqref{eq:groupone} is strictly concave in $(a,b)$. The first bin has at least one survivor, which bounds $a$ above on each nonempty superlevel set, and an event in a bin $j>0$ bounds $a-bj$ below. Together with $b\geq0$ this gives compact superlevel sets.

At the edge $b=0$, optimization gives $z_0=-\log(1-D/L_{\rm b})$ and event probability $q=1-e^{-z_0}=D/L_{\rm b}$. The derivative in the inward direction is
\[
 \partial_b\ell(a,0)=z_0\sum_jj(Y_j-d_j/q)=z_0L_{\rm b}G_K .
\]
Strict concavity gives the claim, including equality. If all events occur in the first bin and some sites survive it, the first-bin likelihood alone has its unique maximizer at $z_0=-\log(1-D/m)$, and the remaining terms approach their upper bound zero only as $b\to\infty$ at that value. The other exceptions follow directly from \eqref{eq:groupone}.
\end{proof}

\begin{proof}[Proof of Proposition~\ref{prop:cov}]
The log likelihood is $\ell(\gamma,r)=\sum_i\delta_ix_i^\top\gamma-rB-\sum_i\exp\{x_i^\top\gamma+\log g_r(X_i)\}$ with $B=\sum_i\delta_iX_i$. The second derivative of $\log g_r(x)$ in $r$ is the variance of a variable with density proportional to $e^{-ru}$ on $[0,x]$, so $\log g_r(x)$ is strictly convex in $r$. Hence each exponent is jointly convex in $(\gamma,r)$ and $\ell$ is jointly concave. Along a direction $(\xi,s)$ the second derivative of the $i$th term is $-\theta_ig_r(X_i)\{(x_i^\top\xi+s\,\partial_r\log g_r(X_i))^2+s^2\partial_r^2\log g_r(X_i)\}$, which is negative for some $i$ unless $\xi=0$ and $s=0$, by full rank. Thus $\ell$ is strictly concave. To see compactness on bounded rate intervals, suppose $\|\gamma_n\|\to\infty$ while $r_n$ stays bounded. Pass to a subsequence with $\gamma_n/\|\gamma_n\|\to\xi$. If some $x_i^\top\xi>0$, the corresponding exponential term dominates all linear terms because the weights $g_{r_n}(X_i)$ are bounded away from zero. Otherwise the design condition forces a strictly negative projection at some detected site, so the sum of linear terms tends to $-\infty$. Thus upper level sets are bounded uniformly on compact rate intervals, and the profile $\ell_p(r)=\max_\gamma\ell(\gamma,r)$ is attained at a unique, continuous $\widehat\gamma(r)$ and is strictly concave on $[0,\infty)$. Maximizing each term separately in its linear predictor gives $\ell_p(r)\leq\sum_{\delta_i=1}\{-\log g_r(X_i)-1\}-rB$, and $g_r(X_i)\geq(1-e^{-X_i})/r$ for $r\geq1$, so $\ell_p(r)\to-\infty$. By the envelope theorem and $\partial_rg_r(x)|_{r=0}=-x^2/2$, the right derivative of $\ell_p$ at zero is $G_x$. The argument now follows the proof of Theorem~\ref{thm:exact}.
\end{proof}

\begin{proof}[Proof of Theorem~\ref{thm:grouped}]
A later event ensures $0<D<L_{\rm b}$. The grouped likelihood is the integral of the exact-time likelihood over the event intervals, and the smooth extension \eqref{eq:stable} permits differentiation under this finite-domain integral at any fixed positive intercept. Its log derivative at $r=0$ is the conditional expectation of the exact-data score given the grouped data under the boundary law, and conditional independence of visits at the boundary gives the stated moments of $S_i$ and $S_i^2$. The intercept score vanishes at the unique boundary optimizer, with strictly negative second derivative there. For compactness: for bounded $r$, $\theta\downarrow0$ forces the probability of any event to zero since $1-e^{-\theta g_r(u)}\leq\theta u$. Taking $\theta\to\infty$ forces survival to a positive lower endpoint to zero. As $r\to\infty$ the probability of a later event is at most $e^{-rl}$ for its positive lower endpoint $l$, because a detected site has $N\geq1$. All other grouped contributions are bounded by one. Thus extended superlevel sets are compact, and the implicit function theorem justifies differentiating the profile at zero. A positive score makes the attained maximum strictly exceed the boundary value.

For $J=1$, the grouped likelihood at rate $r$ has integrated bin hazard $z_j=\lambda(1-e^{-r\Delta})e^{-rj\Delta}$. Profiling the log first-bin hazard $a$ gives, at $r=0$, the derivative $\Delta z_0L_{\rm b}G_K$ by the proof of Theorem~\ref{thm:bins}. Since the map from $(\theta,r)$ to $(a,b)$ is smooth with $b=r\Delta$ and the intercept score vanishes at the boundary optimum, this equals $U_1^g$, which is therefore a positive multiple of $G_K$.
\end{proof}

\begin{proof}[Proof of Proposition~\ref{prop:support}]

Let $\theta_*$ be the boundary optimizer for the relevant protocol. Setting $r=\theta_*/v$ gives the lower bound by continuity. For the upper bound take a sequence of near optimizers with $v\to\infty$. Its likelihood is bounded away from zero. The compactness arguments in Theorems~\ref{thm:exist} and \ref{thm:grouped} keep $\theta=vr$ in a compact subset of $(0,\infty)$, forcing $r\to0$. Each subsequential limit is at most $\ell_0$. The two strict comparisons with $d$ follow immediately.
\end{proof}

\begin{proof}[Proof of Proposition~\ref{prop:bayes}]
Write $L=\prod_iL_i$ and fix $r_1>0$. \emph{Large rates.} Choose a site with $d_i\geq1$. By \eqref{eq:lik}, $L_i=r^{d_i}e^{-\lambda(1-z)}\mathcal T_{d_i}(\lambda z)$ with $z=e^{-rS_i}$, and since $\mathcal T_{d}$ has no constant term, $r^{d_i}\mathcal T_{d_i}(\lambda z)\leq(1+\lambda)^{d_i}\,\max_{1\leq k\leq d_i}\stir{d_i}k\,\sup_{r}r^{d_i}e^{-rS_i}$, a polynomial in $\lambda$. For $r\geq r_1$ the factor $e^{-\lambda(1-z)}\leq e^{-\lambda(1-e^{-r_1S_i})}$ decays exponentially in $\lambda$. Every other site likelihood is bounded by a constant, because $r^{d}\E[N^de^{-rNS}]\leq\sup_{a\geq0}a^de^{-aS}$. Hence $\lambda\int_{r_1}^\infty L\pi_r\,dr\to0$. \emph{Small rates.} Substitute $\theta=\lambda r$. The rescaled integral is $\int_0^{\lambda r_1}L(\lambda,\theta/\lambda)\pi_r(\theta/\lambda)\,d\theta$. By \eqref{eq:stable}, with $r=\theta/\lambda\to0$ the integrand converges pointwise to $\theta^De^{-\theta A}\pi_r(0)$, since the terms with $k<d_i$ carry positive powers of $r$. It is dominated on $r\leq r_1$ by $\sup\pi_r\,e^{-\theta A_{r_1}}\prod_i\sum_k\stir{d_i}k\theta^kr_1^{d_i-k}$, which is integrable because $A_{r_1}>0$. Dominated convergence gives the limit $\pi_r(0)\int_0^\infty\theta^De^{-\theta A}d\theta=\pi_r(0)D!/A^{D+1}$.
\end{proof}

\subsection{Rare detection (Section~\ref{sec:rare})}
\begin{proof}[Proof of Theorem~\ref{thm:rare1}]
For exact observations let $\nu$ be uniform on $[0,1]$. For grouped observations let $\nu$ put mass $1/K$ at $u=j/K$, $0\leq j<K$. In both cases $\Var_\nu(u)=\sigma_K^2$. Define $Q_\rho$ by weighting $\nu$ with the site survival $S_\rho(u)=\exp\{-\lambda(1-e^{-\rho u})\}$ and normalizing. Its mean $\mu_\rho$ is the population exposure mean. The empirical version $\widehat\mu$ is $\sum_iX_i^2/(2\sum_iX_i)$ in rescaled exact time or $\sum_jjY_j/(KL_{\rm b})$ in grouped time.

For an event let $U$ be its exact time or the left endpoint of its bin on the unit scale. The conditional law of $U$ given detection weights $Q_\rho$ by
\[
 w_\rho(u)=\begin{cases}e^{-\rho u},&K=\infty,\\ 1-\exp\{-\lambda(1-e^{-\rho/K})e^{-\rho u}\},&K<\infty.\end{cases}
\]
For fixed $K$, $w_\rho(u)/w_\rho(0)=1-\rho u+O(\rho^2)$ uniformly. Thus the conditional event mean $\eta_\rho$ satisfies $\mu_\rho-\eta_\rho=\rho\Var_{Q_\rho}(u)+O(\rho^2)=\rho\sigma_K^2+O(\rho^2)$, and the conditional event variance tends to $\sigma_K^2$.

The event probability is $1-\exp\{-\lambda(1-e^{-\rho})\}\sim\lambda\rho$, so $D/(m\lambda\rho)\to1$ in probability. Conditional on $D$, the event locations are independent draws from the conditional event law, and the triangular-array central limit theorem applies to their mean $\widehat\eta$, also unconditionally since $D$ diverges. Meanwhile $\widehat\mu-\mu_\rho=\Op(m^{-1/2})$, so after multiplication by $\sqrt{m\lambda\rho}$ the exposure term is $\Op(\rho^{1/2})=\op(1)$, and the correlation between the two means does not matter. Hence
\[
 \frac{\sqrt{m\lambda\rho}}{\sigma_K}\{(\widehat\mu-\widehat\eta)-(\mu_\rho-\eta_\rho)\}\Rightarrow N(0,1).
\]
The standardized mean shift tends to $\sigma_K\sqrt c$ for finite $c$ and diverges for $c=\infty$. The probabilities of no events, and of no events after the first bin for finite $K$, vanish, since their expected count is asymptotic to $m\lambda\rho(1-1/K)$. The sign criteria of Theorems~\ref{thm:exact} and \ref{thm:bins} prove \eqref{eq:limit1}. Finally $p_m/\rho_m\to1$.
\end{proof}

\begin{proof}[Proof of Corollary~\ref{cor:local}]
Let $P_m(x)$ be the log likelihood profiled over the intercept at dimensionless rate $x\geq0$. With the notation of the preceding proof, $P_m'(0)=D(\widehat\mu-\widehat\eta)$ for exact times, and $z_0L_{\rm b}(\widehat\mu-\widehat\eta)$ for grouped times, where $z_0L_{\rm b}/D\to1$ in probability because $D/L_{\rm b}\to0$. In both cases $P_m'(0)/(\sigma_K\sqrt D)\Rightarrow s+Z$.

We show that $-P_m''(x)/D\to\sigma_K^2$ in probability uniformly for $0\leq x\leq C/\sqrt D$, for fixed $C$. For exact times this follows from the variance formula in the proof of Theorem~\ref{thm:exact}: on the unit interval the empirical at-risk fraction lies between $1-D/m$ and one, and the exponential tilt converges uniformly to one. For grouped times use $u_j=j/K$ and $z_j=\exp(a-xu_j)$. The maximizing intercept solves $\sum_jY_jz_j=\sum_jd_jz_j/(1-e^{-z_j})$. Since $1\leq z/(1-e^{-z})\leq1+z$, $D/L_{\rm b}\leq e^a\leq D/(L_{\rm b}e^{-x}-D)$ whenever the denominator is positive, so $e^a\sim D/L_{\rm b}$ uniformly in probability. The negative second derivative of the bin contribution with respect to its linear predictor is $(Y_j-d_j)z_j+O(d_jz_j)$. Divided by $D$ these weights converge uniformly to $1/K$ since $Y_j/m\to1$. Profiling the intercept takes the Schur complement of the intercept entry of the weighted design with rows $(1,-u_j)$, whose normalized value tends to $\Var_\nu(u)=\sigma_K^2$.

By concavity and the score expansion, the probability that the optimizer exceeds $C/\sqrt D$ can be made arbitrarily small by increasing $C$. Taylor expansion on this interval gives
\[
 \sigma_K\sqrt D\,\widehat\rho=\Big(\frac{P_m'(0)}{\sigma_K\sqrt D}\Big)_++\op(1),\qquad W=D\sigma_K^2\widehat\rho^2+\op(1),
\]
and $\sigma_K\sqrt D\rho_m\to s$ in probability. For positive fitted rates the identity $\widehat\lambda\widehat\rho=D/A_{\widehat\rho}$ on the unit scale gives $\widehat\lambda\widehat\rho\sim D/m$, and the grouped identity $\widehat\lambda=e^a/(1-e^{-\widehat\rho/K})$ gives the same equivalent using $L_{\rm b}/m\to K$. Thus $\lambda/\widehat\lambda=\widehat\rho/\rho_m+\op(1)$, including the boundary, and taking the extended reciprocal proves joint convergence.
\end{proof}

\begin{proof}[Proof of Proposition~\ref{prop:info}]
For one visit let $M(t)$ be the stopped counting-process martingale with compensator $\theta\min(t,X)$ and terminal value $M(1)=\delta-\theta X$. The intercept score is $M(1)/\theta$ and the timing score in \eqref{eq:decomp} is $-\int_0^1t\,dM(t)$. Projection off the intercept score replaces $t$ by $t-\bar t_\theta$, and the martingale variance identity gives $I_1(\theta)$. Also $\E M(1)=0$ and $\E M(1)^2=\theta\E X=q$. By independence of visits, each pair product in \eqref{eq:decomp} is orthogonal to every one-visit score, and distinct pair products are uncorrelated, even when they share an index, because some independent centered factor occurs only once. The pair variance is $q^2/\theta^2$. Summing these orthogonal components gives \eqref{eq:info}. A first-order expansion at $\widehat\theta_0$ subtracts the projection on the intercept score with remainder $\op(\sqrt m)$, and the central limit theorem gives the normal limit. The small-$\theta$ limits follow by dominated convergence.
\end{proof}

For the repeated-visit results we suppress the index $m$ in $\rho$ and use three facts. For a given pair of visits the probability of two detections is $\E(1-e^{-N\rho})^2=\rho^2\E N^2+O(\rho^3)$, and a site has three or more detections with probability $O(\rho^3)$, so
\begin{equation}\label{eq:pairs}
 \E\binom{d_i}2=C_J\lambda(\lambda+1)\rho^2+O(\rho^3),\qquad\Prob(d_i=2)=C_J\lambda(\lambda+1)\rho^2+O(\rho^3).
\end{equation}
The number of detections per site has mean $J\lambda\rho+O(\rho^2)$ and variance $O(\rho)$. Since $m\rho\to\infty$, $D/(m\rho)\to J\lambda$ in probability. Also $A/m\to J$ and $m^{-1}\sum_iS_i^2\to J^2$, because $S_i=J$ at undetected sites and $0<S_i\leq J$, so $\widehat\theta_0/\rho\to\lambda$. Finally
\begin{equation}\label{eq:ds}
 \frac{B}{m\rho}=\frac{\sum_id_iS_i}{m\rho}\to J\lambda(J-1/2)
\end{equation}
in probability. Indeed, sites with at least two detections contribute $O(\rho^2)$ in expectation per site. At a site with one detected visit at time $t$, $d_iS_i=J-1+t$, and for a given visit the density of exactly one detection at $t$ is $\E[N\rho e^{-N\rho(t+J-1)}]=\lambda\rho+O(\rho^2)$ uniformly on $[0,1]$. Integrating and summing over visits gives the mean. Boundedness and the $O(\rho)$ probability of any detection bound the variance by $O(\rho)$, and Chebyshev's inequality applies.

\begin{proof}[Proof of Theorem~\ref{thm:rare}]
For exact observations, by \eqref{eq:score}, \eqref{eq:ds} and the facts above, the rescaled score $V_m=\widehat\theta_0U_J$ satisfies
\begin{equation}\label{eq:v}
 V_m=P-m\rho^2C_J\lambda^2+\op(m\rho^2).
\end{equation}
At the critical scale $m\rho^3\to0$, so with probability tending to one no site has three or more detections, and $P$ equals the number of sites with exactly two detections, which by \eqref{eq:pairs} converges to $\Pois(b)$. This proves \eqref{eq:pois}. If $m\rho^2\to0$, Markov's inequality gives $\Prob(P=0)\to1$, and dividing \eqref{eq:v} by $m\rho^2$ gives a negative limit in probability. Theorem~\ref{thm:exact} then certifies the boundary. If $m\rho^2\to\infty$, \eqref{eq:pairs} and bounded $J$ give $\Var(P)=O(m\rho^2)$ and $P/(m\rho^2)\to C_J\lambda(\lambda+1)$, so $V_m/(m\rho^2)\to C_J\lambda>0$ and Theorem~\ref{thm:score} gives a finite estimate. The grouped cases follow from Proposition~\ref{prop:grouprare} below and Corollary~\ref{cor:nopairs}. Finally $p_m/\rho_m\to1$.
\end{proof}

The grouped analogue is needed in the proof of Theorem~\ref{thm:global}.

\begin{proposition}[Rare grouped scores]\label{prop:grouprare}
For unit windows and fixed $K\geq2$, when $J\geq2$ is fixed, $\rho_m\downarrow0$ and $m\rho_m\to\infty$, \eqref{eq:v} holds with $V_m$ replaced by $\widehat\theta_gU_J^g$. Thus the shifted Poisson score limit \eqref{eq:pois} is unchanged, and if $m\rho^2\to\infty$ the probability of a finite grouped estimate tends to one. If $m\rho_m^2\to0$, the probability of a unique boundary maximum tends to one.
\end{proposition}
\begin{proof}
The fraction of sites with a detection tends to zero, so $L_{\rm b}/(mJK)\to1$ and $\widehat\theta_g/\rho\to\lambda$. On undetected sites $Q_i^g=J^2$, and all conditional moments are bounded, so $m^{-1}\sum_iQ_i^g\to J^2$. At a singly detected site, $M_i^g=J-1+\mu$, where the conditional mean $\mu$ approaches the bin midpoint uniformly as $\widehat\theta_g\to0$. The first-detection density is constant to first order on the unit interval, as in the proof of \eqref{eq:ds}, so the mean event-bin midpoint, conditional on a single event, tends to $1/2$. The same variance bound gives $\sum_id_iM_i^g/(m\rho)\to J\lambda(J-1/2)$. The pair count is the same as for exact records. The probability of no event after the first bin tends to zero because the per-site probability of a single later event is asymptotic to $J\lambda\rho(1-1/K)$. The upper regime follows from Theorem~\ref{thm:grouped}. In the lower regime $\Prob(P>0)\leq\E P\to0$ and $\Prob(D>0)\to1$, so Corollary~\ref{cor:nopairs} applies.
\end{proof}

\begin{proof}[Proof of Theorem~\ref{thm:global}]
With probability tending to one all $d_i\leq2$, $P=\Op(1)$, $D\rho\to cJ\lambda$ and $D/m=\Op(\rho)$. First consider exact data. For grouped data regard any completion $x$ of the detected intervals as exact data. On the event $d_i\leq2$ the exact log likelihood is
\begin{equation}\label{eq:base-global}
 \ell(\theta,r)=D\log\theta-\theta A_r-rB+\sum_{i:d_i=2}\log\{1+(r/\theta)e^{rS_i}\}.
\end{equation}
For fixed $r$ the optimizing intercept satisfies $(D-P)/A_r\leq\theta\leq D/A_r$: multiply its score by $\theta$, and each logarithmic correction subtracts a number in $[0,1]$. The first three terms, maximized over $\theta$, have derivative $D\E V_r-B$ in $r$, with $V_r$ as in the proof of Theorem~\ref{thm:exact}. Since $S_i\leq J$, each truncated exponential component has mean at most $J/2$, so $\E V_r\leq J/2$. Also $A_r\leq mJ$. Thus the exact profile satisfies
\begin{equation}\label{eq:envelope}
 \mathcal L_x(r)-\mathcal L_x(0)\leq-(B-DJ/2-PJ)r+P\log\{1+rmJ/(D-P)\}.
\end{equation}
For exact data $B/D\to J-1/2$. For grouped data, uniformly over completions, $B/D\geq J-1/2-1/(2K)+\op(1)$, because at singly detected sites the lower endpoint has limiting discrete uniform law on $\{0,1/K,\ldots,(K-1)/K\}$ and double detections contribute $\Op(1)$ to $B$. Since $J\geq2$ and $K\geq2$, the difference from $J/2$ is strictly positive. Hence for any error probability there are positive constants $k,C,M$ such that, with at least the complementary probability for large $m$, uniformly over completions and $r\geq0$,
\begin{equation}\label{eq:tailglobal}
 \mathcal L_x(r)-\mathcal L_x(0)\leq-k(r/\rho)+M\log(1+Cr/\rho),
\end{equation}
which tends to $-\infty$ as $r/\rho\to\infty$. For grouped data the same bound applies up to $\op(1)$ to the grouped profile relative to its boundary: uniformly over completions $A=mJ+O(D)$, the exact boundary optimum $D/A$ differs relatively from $\theta_*$ by $\Op(\rho)$ since $L_{\rm b}=mJK+O(DK)$, and the loss identity gives $\mathcal L_x(0)-\ell_x(\theta_*,0)=\Op(D\rho^2)=\op(1)$. Exponentiating the uniform bound and integrating over completions proves the grouped assertion. In either case a maximum exists with probability tending to one by Theorems~\ref{thm:exist} and \ref{thm:grouped}, and all global maximizing rates satisfy $\widehat r/\rho=\Op(1)$.

For $r$ in a fixed interval $[0,H\theta_*]$, all profile intercepts satisfy $\theta/\theta_*=1+\Op(\rho)$ uniformly, by the bounds above, $A_r=mJ\{1+\Op(\rho)\}$ and $P/D=\Op(\rho)$. For grouped data the intercept score is the conditional expectation of the exact intercept score under the candidate parameter, so every interior intercept maximum lies between $(D-P)/\sup_xA_r$ and $D/\inf_xA_r$, with the same conclusion.

Put $t=\theta/\theta_*$, $h=r/\theta_*$ and $q_m(t)=\ell(t\theta_*,0)-\ell_0$. For fixed $H$, on $[1/2,2]\times[0,H]$, the contrast with the boundary at the same intercept, $F_m(t,h)$, satisfies
\begin{equation}\label{eq:C2}
 F_m(t,h)=h\{t\theta_*^2mJ^2/2-\theta_*D(J-1/2)\}+P\log(1+h/t)+\op(1),
\end{equation}
with the remainder uniform together with its partial derivatives up to order two (one-sided at $h=0$). For exact records this follows by expanding \eqref{eq:base-global}: undetected sites contribute $th\theta_*^2J^2/2+O(\theta_*^3)$, singly detected sites $-h\theta_*S_i+O(\theta_*^2)$ and doubly detected sites $\log(1+h/t)+O(\theta_*)$. The Taylor remainders hold for the derivatives because $t$ is bounded away from zero and $h$ lies in a compact interval. Summed errors are $\Op(m\rho^3+D\rho^2+P\rho)=\op(1)$, and replacing the mean single-event exposure by $J-1/2$ uses \eqref{eq:ds}. For grouped records integrate each site's exact likelihood ratio relative to the independent exponential model with intercept $t\theta_*$. At a singly detected site the logarithm of the conditional expectation of the ratio is $-h\theta_*(J-1+u_i)+O(\theta_*^2)$, where $u_i$ is the event-bin midpoint, because the normalized truncated exponential density on the bin differs from the uniform density by $O(\theta_*)$ uniformly with its first two $t$ derivatives. At a double-detection site the ratio is $1+h/t+O(\theta_*)$ in the same sense. The midpoint mean tends to $1/2$ by Proposition~\ref{prop:grouprare}, which proves \eqref{eq:C2}.

In both cases $q_m'(1)=0$ and $q_m''(t)/D=-1/t^2+\op(1)$ uniformly on $[1/2,2]$, while $F_m$ and its first two derivatives are $\Op(1)$. For grouped records the curvature assertion follows by differentiating $D\log(1-e^{-t\theta_*/K})-(L_{\rm b}-D)t\theta_*/K$: the normalized curvature is $-(\theta_*/K)^2 e^{t\theta_*/K}/(e^{t\theta_*/K}-1)^2$. The intercept maxima are interior with high probability, and negative curvature gives uniqueness for each $h\in[0,H]$. The optimizing curve $t_m(h)$ satisfies $t_m(h)-1=\Op(1/D)$ and $t_m'(h)=\Op(1/D)$ uniformly, by the score equation and implicit differentiation. The envelope and Schur-complement formulas, with first derivative $F_{m,h}(t_m,h)$ and second derivative $F_{m,hh}-F_{m,ht}^2/(q_m''+F_{m,tt})$, give
\begin{equation}\label{eq:profileC2}
 \mathcal L(h\theta_*)-\ell_0=P\log(1+h)-ah+\op(1)\quad\text{in }C^2[0,H],
\end{equation}
since the linear coefficient in \eqref{eq:C2} at $t=1$ tends to $-a$.

At the boundary the derivative in $h$ is exactly $\theta_*U_*$. The convergence in $C^2$ concerns the difference from the displayed random function of the observed $P$. No coupling between $P$ and its limiting Poisson variable is required.

The tail bound \eqref{eq:tailglobal}, $\theta_*/\rho\to\lambda$ and $P\Rightarrow Z$ allow maximization of \eqref{eq:profileC2} on the whole half-line. Restrict to $P\leq M'$ and all maximizers in $[0,H]$ with $H>M'/a+1$. The excluded probability can be made arbitrarily small. For each of the finitely many values of $P$, the leading function has a unique maximum at $(P/a-1)_+$, separated from points a fixed distance away. Uniform approximation gives $\widehat r/\theta_*-(P/a-1)_+\to0$ in probability, jointly with the maximum value, and the intercept ratio proves \eqref{eq:global}. For the classification,  on $1\leq P\leq M'$ the profile has strictly negative second derivative on $[0,H]$ with high probability by \eqref{eq:profileC2}, and on $P=0$ its first derivative is strictly negative. Since all global maxima lie in $[0,H]$, the sign of $\theta_*U_*$ decides the boundary on events whose probabilities tend to one. When $a$ is not an integer, $\Prob(Z=a)=0$ and $\Prob(U_*\leq0)\to\Prob(Z<a)$.
\end{proof}

\begin{proof}[Proof of Theorem~\ref{thm:tie}]
Ignore the vanishing event of triple detections, and write $H_m=\sum_{i:d_i=1}(u_i-1/2)$, where $u_i$ is the exact event time or the midpoint of its bin. In either recording protocol $\theta_*=D/(mJ)\{1+\Op(\rho)\}$, $\sum_iS_i^2=mJ^2+\Op(D)$ (or the corresponding conditional second moments), and the sum of event-weighted exposures is $(J-1/2)D+H_m+\Op(1)$, where for grouped data the last error includes the uniform $O(\theta_*)$ difference between conditional means and midpoints. Inserting these in \eqref{eq:score} or \eqref{eq:gscore} gives
\[
 \theta_*U_*=P-\frac{J-1}{2Jm}D^2-\frac D{mJ}H_m+\Op(\rho).
\]
For fixed $k\geq0$ condition on exactly $k$ doubly detected sites and no triples. The other records are independent draws conditional on $d_i\leq1$: one detection has probability $J\lambda\rho+O(\rho^2)$, and given one detection $u_i$ has mean $1/2+O(\rho)$ and variance $\sigma_K^2+O(\rho)$. The bounded triangular-array central limit theorem gives
\[
 \frac{(D-mJ\lambda\rho,\,H_m)}{\sqrt{mJ\lambda\rho}}\Rightarrow N_2\{0,\mathrm{diag}(1,\sigma_K^2)\}
\]
under each such conditioning. Since the probability of triples vanishes and the double count converges to a Poisson variable, joint convergence holds with independent limits. Linearizing in $D$ and $H_m$ about $mJ\lambda\rho$ and zero gives the fluctuation $-\lambda\rho\{(J-1)(D-mJ\lambda\rho)+H_m\}+\Op(\rho)$, and the deterministic term is $-a_m$. Division by $\sqrt\rho$ proves \eqref{eq:tiejoint}, with variance $(\lambda\rho)^2\,mJ\lambda\rho\{(J-1)^2+\sigma_K^2\}/\rho=J\lambda^3m\rho^2\{(J-1)^2+\sigma_K^2\}\to\omega_K^2$. On $P=a$ the sign threshold for the normal coordinate is $(a_m-a)/\sqrt\rho$. On $P\neq a$ the sign is asymptotically determined by $P-a$. Theorem~\ref{thm:global} then gives \eqref{eq:tieprob}, including infinite drift by tightness. The same conclusions hold with $p_m$ in place of $\rho_m$, because $m(p_m^2-\rho_m^2)=O(m\rho_m^3)=O(\rho_m)=o(\sqrt{\rho_m})$.
\end{proof}

\begin{proof}[Proof of Corollary~\ref{cor:set}]
Use the notation $t=\theta/\theta_*$ and $h=r/\theta_*$ from the proof of Theorem~\ref{thm:global}. The constraint is $h=\eta t$. Evaluating at $t=1$ and using \eqref{eq:C2} gives the uniform lower bound $g_P(\eta)+\op(1)$ for $\eta\in[0,L]$. Its infimum is bounded below in probability. By \eqref{eq:tailglobal} and $\theta_*/\rho\to\lambda$, for any prescribed error probability we may restrict all constrained near-maximizers to $0\leq h\leq H$ with $H$ sufficiently large, uniformly in $\eta$.

For bounded $h$, hold $h$ fixed when differentiating in $t$. For exact data, the score multiplied by $t$ lies between $D-P-t\theta_* A_{h\theta_*}$ and $D-t\theta_* A_{h\theta_*}$ on the event of no triples. For grouped data take the conditional average over completions, using their uniform bounds. Since $\theta_* A_{h\theta_*}/D=1+\op(1)$ uniformly and $P/D=\op(1)$, the likelihood at fixed $h$ increases up to at least $1/2$ and decreases beyond 2 with probability tending to one. At either endpoint $q_m(t)$ is below zero by order $D$ and $F_m(t,h)=\Op(1)$. Thus no constrained near-maximizer lies outside $[1/2,2]$. On that interval $q_m(t)/D$ converges uniformly in probability to $\log t-t+1$ by the curvature bound. The same argument forces $t=1+\op(1)$ uniformly over constrained near-maximizers.

Now $q_m(t)\leq0$ and $F_m(t,\eta t)=F_m(1,\eta)+\op(1)$ uniformly by the derivative bounds in \eqref{eq:C2}. This supplies the upper bound and proves compact convergence. The joint approximation with Theorem~\ref{thm:global} gives
\[
 (W,W-2\mathcal R_m(\eta_0))\Rightarrow(W_Z,R_Z).
\]
Apply Proposition~\ref{prop:support} to the first coordinate and the definition of $\mathcal C_d$ to the second. The exclusions on $d$ remove all ambiguity from equality.
\end{proof}

\subsection{Identification and heterogeneity (Section~\ref{sec:ident})}
\begin{proof}[Proof of Proposition~\ref{prop:ident}]
(a) For one visit, \eqref{eq:pgf} gives $S(t)=\exp\{-\lambda F(t)\}$ on $[0,\tau]$, and the law of the censored record is determined by $S$ on $[0,\tau]$. Given $(\lambda,F)$ and any $\lambda'\geq\lambda F(\tau)=-\log S(\tau)$, define $F'(t)=\lambda F(t)/\lambda'$ for $t\leq\tau$, and let $F'$ place its remaining mass $1-F'(\tau)\geq0$ beyond $\tau$. Then $F'$ is a distribution function and $(\lambda',F')$ gives the same $S$ on $[0,\tau]$. Conversely, any compatible $(\lambda',F')$ has $\lambda'\geq\lambda'F'(\tau)=-\log S(\tau)$.
(b) For two visits, \eqref{eq:pgf} gives $\log S_{jk}(t,u)=-\lambda\{1-w_j(t)w_k(u)\}$ and $\log S_j(t)=-\lambda F_j(t)$. Hence $\log S_{jk}(t,u)-\log S_j(t)-\log S_k(u)=\lambda\{w_j(t)w_k(u)-1+F_j(t)+F_k(u)\}=\lambda F_j(t)F_k(u)$, and division by $\log S_j(t)\log S_k(u)=\lambda^2F_j(t)F_k(u)$ gives \eqref{eq:identity}. For the estimator, $\widehat S_{12}>\widehat S_1\widehat S_2$ is equivalent to $1-(D_1+D_2-P)/m>(1-D_1/m)(1-D_2/m)$, that is, $P>D_1D_2/m$.
\end{proof}

\begin{proof}[Proof of Theorem~\ref{thm:mis}]
Put $\kappa_0=\E_0\delta$ and $\omega_0=\E_0(\delta X)$. The population profile is, up to a constant, $-\kappa_0\log\int_0^\tau e^{-rt}S_0(t)\,dt-r\omega_0$. As in the proof of Theorem~\ref{thm:exact}, it is strictly concave and tends to $-\infty$ as $r\to\infty$. Its initial derivative is $\kappa_0\E_{Q_0}t-\omega_0$. Since $\kappa_0=\int_0^\tau h_0S_0$ and $\omega_0=\int_0^\tau th_0S_0$, this equals $-\E_0X\,\Cov_{Q_0}\{t,h_0(t)\}$. The sign statements for samples follow from the law of large numbers applied to \eqref{eq:gap}.
\end{proof}

\begin{proof}[Proof of Proposition~\ref{prop:hetbound}]
Expand $1-\prod_j(1-F_j)$ in \eqref{eq:pgf}. Each product of degree at least two, multiplied by $\lambda$, vanishes because each $\lambda F_j$ is bounded. Conversely, evaluate \eqref{eq:identity} at the two nondegenerate cutpoints. The numerator tends to zero under independence and the denominator has a positive limit. Thus $1/\lambda\to0$.

For the binary model write $s_j=\Prob(Y_j=0)$ and $s_{12}=\Prob(Y_1=Y_2=0)$ with $Y_j$ the detection indicator. The four probabilities are $s_{12},s_2-s_{12},s_1-s_{12},1-s_1-s_2+s_{12}$. At nondegenerate margins define $a_j=-\log s_j$ and, when $s_{12}>s_1s_2$, $d=\log\{s_{12}/(s_1s_2)\}$. Since $s_{12}\leq\min(s_1,s_2)$, $0<d\leq\min(a_1,a_2)$. The choice $\lambda=a_1a_2/d$, $p_j=a_j/\lambda$ therefore realizes every positively associated table with these margins. Conversely every finite model point has positive association. The empirical table is the unique unrestricted multinomial maximizer, including when some cells are zero, by the nonnegativity and equality condition of relative entropy. Empirical positive association is precisely $P>D_1D_2/m$.

If empirical association is nonpositive, the segment from any positive-association table of finite log likelihood to the empirical table crosses independence. The log likelihood is concave along the segment and is strictly larger at the empirical endpoint than at the starting point. It is thus strictly larger at the crossing as well. Among independent tables the unique maximizer matches the two empirical margins, and is approached by taking $\lambda\to\infty$ with $\lambda p_j$ fixed at $-\log\widehat S_j$. Any competing degenerate margin has zero likelihood by assumption. Compactness of the probability simplex and upper semicontinuity now force every maximizing sequence to converge to this independent table. Part (a) forces divergence of $\lambda$.

Under a common $p$, the two discordant cells have identical probability. Replacing the two observed frequencies by their average leaves the objective unchanged. The symmetrized table has marginal detection rate $\bar q$ and unchanged double count. The optimizer from (b) applied to this table is symmetric, including its limiting version, and the condition becomes $P>m\bar q^2$.
\end{proof}

\begin{proof}[Proof of Proposition~\ref{prop:nb}]
By \eqref{eq:pgf}, the joint survival function is $\{1+\lambda(1-e^{-rs})/k\}^{-k}$ with $s=\sum_jt_j$. As $r\to0$ with $\lambda r\to\theta$, $\lambda(1-e^{-rs})\to\theta s$. If a site rate $\Gamma$ has a gamma distribution with shape $k$ and mean $\theta$, then $\E e^{-\Gamma s}=(1+\theta s/k)^{-k}$, which is the joint survival function of $J$ conditionally independent exponential times with rate $\Gamma$.
\end{proof}

\begin{proof}[Proof of Proposition~\ref{prop:pm}]
Consider any sequence with $\lambda\to\infty$ and positive limiting first-bin survival. Let $u_\lambda=r_1$ and put $A_\lambda=\lambda(1-c)$ and $B_\lambda=\lambda c$. Then
\[
 -\log S(t)=A_\lambda(1-e^{-rt})+B_\lambda(1-e^{-u_\lambda t}).
\]
Each term is bounded at $\Delta$. Since $r\leq u_\lambda$, also $\lambda(1-e^{-r\Delta})$ is bounded, so $r\to0$ and $\lambda r$ is bounded. Pass to a subsequence with $u_\lambda\to u\in[0,\infty]$ and $A_\lambda r$ convergent. If $u>0$, $B_\lambda$ is bounded and a further subsequence gives the asserted form. If $u=0$, $B_\lambda u_\lambda$ is bounded, and both contributions converge along a subsequence to linear functions. This case is included by setting $\alpha=0$. Independence follows from Proposition~\ref{prop:hetbound}(a). Conversely take $c=(\alpha+1/\lambda)/\lambda$, $r=(\theta+1/\lambda)/\lambda$ and $r_1=u$ for finite $u>0$, or $r_1=\lambda$ for $u=\infty$. These choices realize the specified limit.

The construction yields the lower bound for the limiting profile by approximating any boundary law of positive likelihood. For the upper bound, take near-maximizers along a sequence realizing the limit superior. The previous lower bound keeps their likelihood bounded away from zero, since a positive constant hazard gives positive probability to every cell. A detection after the first bin bounds first-bin survival away from zero. Extracting a convergent subsequence of the finitely many survival probabilities and applying the characterization proves the upper bound by continuity of the cell likelihood.
\end{proof}

\section{Additional numerical results and implementation}\label{app:num}
\subsection{One visit}
For Table~\ref{tab:hetpop}, independent individual rates have mean $\bar r$ and shape $k$, giving $w(t)=(1+\bar r t/k)^{-k}$. We set $\bar r=k\{(1-p)^{-1/k}-1\}$ and maximize the population profile in Theorem~\ref{thm:mis} by quadrature. The remaining tables report Monte Carlo results under homogeneous detection. Exceptional samples with no events or no later grouped events are separately identified in the simulation files. No such sample was excluded in the coverage runs.
\begin{table}[!htbp]
\centering\small
\caption{One-visit population targets of the homogeneous model when individual detection rates follow a gamma distribution with shape $k$ ($k=\infty$ is the homogeneous model). True mean abundance $\lambda_0=1$, unit window, exact times. $p$ is the true marginal individual detection probability and $p^*$ the target value.}\label{tab:hetpop}
\begin{tabular}{rrrr@{\qquad}rrrr}
\toprule
$p$ & $k$ & $\lambda^*/\lambda_0$ & $p^*$ & $p$ & $k$ & $\lambda^*/\lambda_0$ & $p^*$\\
\midrule
0.1 & $\infty$ & 1.000 & 0.100 & 0.3 & 2 & 0.722 & 0.416\\
0.1 & 4 & 0.810 & 0.123 & 0.3 & 1 & 0.585 & 0.513\\
0.1 & 2 & 0.684 & 0.146 & 0.3 & 0.5 & 0.453 & 0.663\\
0.1 & 1 & 0.526 & 0.190 & 0.5 & $\infty$ & 1.000 & 0.500\\
0.1 & 0.5 & 0.369 & 0.271 & 0.5 & 4 & 0.859 & 0.582\\
0.3 & $\infty$ & 1.000 & 0.300 & 0.5 & 2 & 0.768 & 0.652\\
0.3 & 4 & 0.833 & 0.360 & 0.5 & 1 & 0.659 & 0.760\\
 & & & & 0.5 & 0.5 & 0.564 & 0.889\\
\bottomrule
\end{tabular}
\end{table}
\begin{table}[!htbp]
\centering\small
\caption{Single-visit infinite-abundance frequencies at $\lambda=1$. The lower block holds $m\rho^3=12$ fixed. Its limits \eqref{eq:limit1} are 0.1587 (exact), 0.1932 (two bins) and 0.1599 (ten bins).}\label{tab:sim1}
\begin{tabular}{rrrrr}
\toprule
Sites & $p$ & Exact & Two bins & Ten bins\\
\midrule
385 & 0.0500 & 0.4705 & 0.4963 & 0.4687 \\
385 & 0.1000 & 0.4332 & 0.4375 & 0.4322 \\
385 & 0.2000 & 0.2941 & 0.3207 & 0.2935 \\
385 & 0.3000 & 0.1555 & 0.1921 & 0.1574 \\
385 & 0.5000 & 0.0062 & 0.0174 & 0.0065 \\
385 & 0.7000 & 0.0000 & 0.0001 & 0.0000 \\
\midrule
500 & 0.2506 & 0.1941 & 0.2280 & 0.1955 \\
2000 & 0.1662 & 0.1836 & 0.2248 & 0.1836 \\
8000 & 0.1082 & 0.1788 & 0.2121 & 0.1787 \\
32000 & 0.0696 & 0.1674 & 0.2066 & 0.1705 \\
\bottomrule
\end{tabular}
\end{table}
\begin{table}[!htbp]
\centering\small
\caption{Single-visit profile likelihood sets with cutoff 3.84 at $\lambda=1$, 2{,}000 data sets per setting. Bdry, proportion of boundary fits. Unb, proportion of sets unbounded above. Cov, proportion of sets containing $\lambda=1$.}\label{tab:cover}
\begin{tabular}{rrrrrrrr}
\toprule
 & & \multicolumn{3}{c}{Exact times} & \multicolumn{3}{c}{Ten bins}\\
\cmidrule(lr){3-5}\cmidrule(lr){6-8}
Sites & $p$ & Bdry & Unb & Cov & Bdry & Unb & Cov\\
\midrule
100 & 0.1 & 0.4550 & 0.9665 & 0.9715 & 0.4545 & 0.9665 & 0.9715 \\
100 & 0.2 & 0.3920 & 0.9510 & 0.9755 & 0.3875 & 0.9535 & 0.9755 \\
100 & 0.3 & 0.3010 & 0.9205 & 0.9750 & 0.2970 & 0.9200 & 0.9770 \\
100 & 0.5 & 0.1120 & 0.7750 & 0.9545 & 0.1125 & 0.7700 & 0.9565 \\
385 & 0.1 & 0.4280 & 0.9650 & 0.9760 & 0.4295 & 0.9610 & 0.9765 \\
385 & 0.2 & 0.2920 & 0.9275 & 0.9725 & 0.2930 & 0.9230 & 0.9730 \\
385 & 0.3 & 0.1395 & 0.8265 & 0.9670 & 0.1430 & 0.8280 & 0.9660 \\
385 & 0.5 & 0.0080 & 0.3225 & 0.9515 & 0.0095 & 0.3285 & 0.9510 \\
\bottomrule
\end{tabular}
\end{table}
\begin{table}[!htbp]
\centering\small
\caption{Single-visit simulated infinite-fit frequency (Sim) and the limit $\Phi(-\sigma_K\{m\lambda\rho^3\}^{1/2})$ of Theorem~\ref{thm:rare1} (Lim) at 385 sites.}\label{tab:approx}
\begin{tabular}{rrrrrrrr}
\toprule
 & & \multicolumn{2}{c}{Exact} & \multicolumn{2}{c}{Two bins} & \multicolumn{2}{c}{Ten bins}\\
\cmidrule(lr){3-4}\cmidrule(lr){5-6}\cmidrule(lr){7-8}
$\lambda$ & $p$ & Sim & Lim & Sim & Lim & Sim & Lim\\
\midrule
1 & 0.05 & 0.4705 & 0.4738 & 0.4963 & 0.4773 & 0.4687 & 0.4739 \\
1 & 0.10 & 0.4332 & 0.4232 & 0.4375 & 0.4334 & 0.4322 & 0.4236 \\
1 & 0.20 & 0.2941 & 0.2752 & 0.3207 & 0.3026 & 0.2935 & 0.2762 \\
1 & 0.30 & 0.1555 & 0.1138 & 0.1921 & 0.1480 & 0.1574 & 0.1150 \\
1 & 0.50 & 0.0062 & 0.0005 & 0.0174 & 0.0023 & 0.0065 & 0.0006 \\
1 & 0.70 & 0.0000 & 0.0000 & 0.0001 & 0.0000 & 0.0000 & 0.0000 \\
3 & 0.05 & 0.4478 & 0.4546 & 0.4562 & 0.4607 & 0.4496 & 0.4549 \\
3 & 0.10 & 0.3905 & 0.3686 & 0.3979 & 0.3857 & 0.3896 & 0.3693 \\
3 & 0.20 & 0.2074 & 0.1505 & 0.2400 & 0.1852 & 0.2111 & 0.1518 \\
3 & 0.30 & 0.0646 & 0.0183 & 0.0963 & 0.0352 & 0.0643 & 0.0188 \\
3 & 0.50 & 0.0005 & 0.0000 & 0.0040 & 0.0000 & 0.0005 & 0.0000 \\
3 & 0.70 & 0.0000 & 0.0000 & 0.0000 & 0.0000 & 0.0000 & 0.0000 \\
\bottomrule
\end{tabular}
\end{table}

\FloatBarrier
\subsection{Repeated visits and numerical maximization}
For exact times write the Touchard polynomial of degree $d_i>0$ as $z\prod_k(z+\beta_{ik})$ with $\beta_{ik}>0$. Put $Q=\sum_i(d_i-1)_+$ and $S_{\max}=\max_iS_i$. The correction to $D\log\theta-\theta A_r-rB$ is a sum of $Q$ terms $\log(1+\beta_{ik}re^{rS_i}/\theta)$. Its intercept score implies $\widehat\theta(r)\geq(D-Q)/A_r$. As in \eqref{eq:envelope}, using $A_r\leq A$ and $\E V_r\leq S_{\max}/2$ gives
\[
 \mathcal L(r)-\ell_0\leq
 -\{B-(D/2+Q)S_{\max}\}r+
 \sum_{i,k}\log\left(1+\frac{\beta_{ik}rA}{D-Q}\right).
\]
The right side is concave and vanishes at zero. A negative value at a positive endpoint excludes all larger rates. This certifies the tail only. A grid search on the remaining compact interval can still miss a local mode. For the results in Table~\ref{tab:lr}, constrained fits at $\lambda=1$ used a separate grid of 61 log rates from $-18$ to 2 and scalar refinement between the two neighbors of the best point.
\begin{table}[!htbp]
\centering\small
\caption{Repeated visits at the critical scale $m\rho^2=c$, $\lambda=1$. $F_+$: frequency of a nonpositive score (upper bound for boundary fits) at three sample sizes. The column $F_-$ gives the certified boundary frequency at $m=4000$. The probabilities $\Prob(Z<a)$ and $\Prob(Z\leq a)$ bracket the limiting score probability. The value $F_\infty$ is the limiting boundary probability of Theorems~\ref{thm:global} and \ref{thm:tie}, with an integer atom split in half.}\label{tab:sim2}
\begin{tabular}{rrrrrrrrr}
\toprule
 & & \multicolumn{3}{c}{$F_+$} & & & & \\
\cmidrule(lr){3-5}
$J$ & $c$ & $m=250$ & 1000 & 4000 & $F_-$ & $\Prob(Z<a)$ & $\Prob(Z\leq a)$ & $F_\infty$\\
\midrule
2 & 0.5 & 0.4050 & 0.3925 & 0.3892 & 0.3892 & 0.3679 & 0.3679 & 0.3679\\
2 & 2.0 & 0.1710 & 0.1613 & 0.1502 & 0.0262 & 0.0916 & 0.2381 & 0.1648\\
3 & 0.5 & 0.2248 & 0.2402 & 0.2258 & 0.0558 & 0.1991 & 0.1991 & 0.1991\\
3 & 2.0 & 0.0432 & 0.0355 & 0.0350 & 0.0003 & 0.0203 & 0.0458 & 0.0331\\
5 & 0.5 & 0.0622 & 0.0503 & 0.0537 & 0.0000 & 0.0293 & 0.0671 & 0.0482\\
5 & 2.0 & 0.0018 & 0.0003 & 0.0003 & 0.0000 & 0.0002 & 0.0004 & 0.0003\\
\bottomrule
\end{tabular}
\end{table}

\subsection{Additional simulation summaries}
The paired P-E and P-M fits below use a numerical flag for $\widehat\lambda\geq10^4$. For the approximate Pearson check we use the pooling in Section~\ref{sec:field} and a chi-squared reference with the number of pooled cells minus one minus the nominal parameter count. The test rejects in up to 9.5\% of samples under the P-M family including its arrival limit. The field analysis uses a refitted bootstrap. Here the AIC column compares P-M only with P-E.
\begin{table}[!htbp]
\centering\footnotesize\setlength{\tabcolsep}{3.5pt}
\caption{Simulation under the paired field design ($m=385$, $J=2$, ten one-minute bins), 1{,}000 data sets per true model. Med: median of $\widehat\lambda/\lambda$. Bd: \% flagged fits. Cov: \% of profile likelihood sets (cutoff 3.84) containing the true $\lambda$. GOF: \% rejected at the 5\% level by the approximate Pearson test. Unb: \% with gain below 3.84. AIC: \% of data sets in which AIC prefers the two-state model. Pair: median of $\widetilde\lambda/\lambda$.}\label{tab:simhet}
\begin{tabular}{lrrrrrrrrrrrrr}
\toprule
 & & \multicolumn{2}{c}{One visit, P-E} & \multicolumn{3}{c}{Paired, P-E} & \multicolumn{5}{c}{Paired, P-M} & & \\
\cmidrule(lr){3-4}\cmidrule(lr){5-7}\cmidrule(lr){8-12}
True model & $\lambda$ & Med & Bd & Med & Cov & GOF & Med & Bd & Unb & Cov & GOF & AIC & Pair\\
\midrule
Homogeneous & 0.6 & 0.99 & 20.9 & 1.02 & 95.5 & 5.4 & 1.04 & 0.0 & 0.1 & 95.6 & 8.4 & 4.0 & 1.00 \\
Arrival & 0.256 & 0.40 & 0.0 & 0.83 & 83.6 & 96.5 & 1.01 & 0.0 & 0.3 & 94.9 & 9.5 & 100.0 & 0.99 \\
Two-state, rare & 0.905 & 0.20 & 0.0 & 0.67 & 69.4 & 100.0 & 1.03 & 0.3 & 18.7 & 94.0 & 5.2 & 100.0 & 1.01 \\
Two-state, common & 4.69 & 0.33 & 0.0 & 0.53 & 0.0 & 100.0 & 1.03 & 0.2 & 6.5 & 96.0 & 4.6 & 100.0 & 1.02 \\
\bottomrule
\end{tabular}
\end{table}

\FloatBarrier
\subsection{Field diagnostics and sensitivity analyses}
For P-E the paired likelihood was evaluated both by cell probabilities and by a positive-term formula. For a site with two detections, put $s$ equal to the sum of the two lower bin endpoints, $z_1=\theta e^{-rs}g_r(\Delta)$ and $z_2=z_1 e^{-r\Delta}$. Its probability is
\[
 e^{-\theta g_r(s)}
 \{(1-e^{-z_1})^2 + e^{-z_1-z_2}(1-e^{-(z_1-z_2)})\}.
\]
For NB-E we use $\log S(s)=-k\log(1+\theta g_r(s)/k)$, evaluating $g_r(s)$ by \texttt{-expm1(-r*s)/r} with $g_0(s)=s$, and the outer logarithm by \texttt{log1p}. For NB-M we form the product of individual survivals on the log scale and compare the finite search to the fixed-size limit and Poisson submodel. These safeguards reduce cancellation when $\lambda$ is large and the individual probability is small. AIC uses 2, 3, 3, 4, 4, 5, 5 and 3 parameters respectively in the order of Table~\ref{tab:aic}. Nominal parameter counts need not represent effective dimension at a boundary.

For profile limits we traced outwards from the maximum, optimized nuisance parameters by continuation and located the first crossings of the cutoff. Thus the reported endpoints describe the component containing the fitted point. Pair and count intervals use the 2.5th and 97.5th percentiles over 2,000 site resamples (seed 20261217). The summaries code undefined or nonpositive-association binary ratios and nonpositive count covariances as $+\infty$ by convention. Table~\ref{tab:margins} separates degenerate binary margins in the subset experiment.

For each species we generated 10,000 unpaired 50-site subsets per visit for the single-visit diagnostics, 2,000 paired subsets for the grouped score and 500 paired subsets for the binary comparisons. All subsets were sampled without replacement within a replicate. The paired score column in Table~\ref{tab:diag} records nonpositive scores only among samples with a later detection, divided by all replicates. Samples outside this score calculation are recorded separately in the code outputs. These percentages describe the empirical survey design, not independent field replications.
\begin{table}[!htbp]
\centering\small
\caption{Boundary diagnostics under the homogeneous model, ten one-minute bins. Each visit shows the detection count $D$, exposure gap $G_{10}$ in bins, gain $W$ and percentage of 50-site subsets with infinite estimates. The paired columns show the double count $P$, gain $W$ and percentage with a nonpositive grouped score and a later detection.}\label{tab:diag}
\begin{tabular}{lrrrrrrrrrrr}
\toprule
 & \multicolumn{4}{c}{Visit 1} & \multicolumn{4}{c}{Visit 2} & \multicolumn{3}{c}{Paired}\\
\cmidrule(lr){2-5}\cmidrule(lr){6-9}\cmidrule(lr){10-12}
Species & $D$ & $G_{10}$ & $W$ & $\%_\infty$ & $D$ & $G_{10}$ & $W$ & $\%_\infty$ & $P$ & $W$ & $\%_{U\leq0}$\\
\midrule
CHSP & 29 & 1.85 & 12.8 & 11.7 & 34 & 1.31 & 7.3 & 17.8 & 7 & 10.6 & 36.1 \\
COYE & 100 & 1.88 & 46.9 & 0.9 & 106 & 2.29 & 75.4 & 0.2 & 55 & 98.0 & 0.1 \\
GWWA & 34 & 2.17 & 21.0 & 8.0 & 36 & 1.19 & 6.4 & 23.4 & 15 & 44.9 & 10.8 \\
OVEN & 365 & 1.32 & 271.2 & 0.3 & 363 & 1.44 & 276.8 & 0.1 & 351 & 468.2 & 0.0 \\
REVI & 284 & 2.45 & 309.8 & 0.0 & 303 & 2.28 & 295.0 & 0.0 & 235 & 260.4 & 0.0 \\
TUTI & 62 & 1.87 & 28.2 & 5.3 & 54 & 1.70 & 19.9 & 6.3 & 17 & 20.2 & 11.8 \\
WBNU & 76 & 1.70 & 28.5 & 2.3 & 53 & 1.49 & 15.0 & 8.2 & 21 & 22.9 & 7.6 \\
WOTH & 25 & 3.38 & 42.3 & 2.2 & 32 & 2.91 & 37.9 & 2.9 & 9 & 31.8 & 23.4 \\
\bottomrule
\end{tabular}
\par\smallskip
\begin{minipage}{.96\linewidth}\footnotesize
Chipping Sparrow (CHSP), Common Yellowthroat (COYE), Golden-winged Warbler (GWWA), Ovenbird (OVEN), Red-eyed Vireo (REVI), Tufted Titmouse (TUTI), White-breasted Nuthatch (WBNU) and Wood Thrush (WOTH).
\end{minipage}
\end{table}
\begin{table}[!htbp]
\centering\small
\caption{Golden-winged Warbler: single-visit homogeneous fits under three codings of the three discordant records and three time resolutions ($K$ equal bins).}\label{tab:gwwa}
\begin{tabular}{rrrrrrrr}
\toprule
 & & \multicolumn{2}{c}{Censored} & \multicolumn{2}{c}{Dropped} & \multicolumn{2}{c}{Final minute}\\
\cmidrule(lr){3-4}\cmidrule(lr){5-6}\cmidrule(lr){7-8}
Visit & $K$ & $\widehat\lambda$ & $W$ & $\widehat\lambda$ & $W$ & $\widehat\lambda$ & $W$\\
\midrule
1 & 2 & 0.1078 & 7.11 & 0.1081 & 7.11 & 0.1157 & 5.94\\
1 & 5 & 0.0984 & 18.07 & 0.0986 & 18.07 & 0.1037 & 15.33\\
1 & 10 & 0.0975 & 20.99 & 0.0978 & 20.99 & 0.1026 & 17.73\\
2 & 2 & 0.2246 & 0.73 & 0.2260 & 0.73 & 0.3809 & 0.24\\
2 & 5 & 0.1324 & 5.04 & 0.1332 & 5.03 & 0.1655 & 2.90\\
2 & 10 & 0.1265 & 6.37 & 0.1272 & 6.36 & 0.1557 & 3.71\\
\bottomrule
\end{tabular}
\end{table}

\begin{table}[!htbp]\centering\small
\caption{Binary likelihood classifications for 500 paired subsets of 50 sites per species. Zero and full refer to a degenerate margin on at least one visit. The remaining columns refer to the two binary models in Proposition~\ref{prop:hetbound}. In 24 samples only the free-margin fit was finite.}\label{tab:margins}
\begin{tabular}{lrrrrr}\toprule
Species & Zero & Full & Both infinite & Only free finite & Both finite\\\midrule
CHSP & 14 & 0 & 184 & 0 & 302 \\
COYE & 0 & 0 & 4 & 0 & 496 \\
GWWA & 3 & 0 & 66 & 0 & 431 \\
OVEN & 0 & 46 & 104 & 0 & 350 \\
REVI & 0 & 0 & 74 & 11 & 415 \\
TUTI & 1 & 0 & 70 & 4 & 425 \\
WBNU & 1 & 0 & 64 & 9 & 426 \\
WOTH & 13 & 0 & 113 & 0 & 374 \\
\bottomrule\end{tabular}\end{table}

\FloatBarrier
\subsection{Projection under fitted two-state detection}
We treated the fitted P-M cell probabilities as a hypothetical population and maximized the P-E log likelihood with those probabilities as weights. With one visit we used their marginal distribution. The resulting ratios in Table~\ref{tab:pm} quantify the consequences of this specific working alternative. For Red-eyed Vireo, for example, the projected one-visit and paired means were 1.54 and 2.48, compared with 4.69 in P-M. These contrasts do not establish the direction of bias for an unknown field population.
\begin{table}[!htbp]
\centering\small
\caption{Two-state fits and projections onto the homogeneous model. $c$: probability of the conspicuous state on a visit. The rates $r_1$ and $r$ are per minute ($r_1=\infty$: arrival approximation for fitted rates above 20 per minute). The quantity $p_{10}$ is the probability that an individual is detected in ten minutes. $\lambda^*/\lambda$: population target of the homogeneous model divided by the two-state abundance, when the fitted two-state model is true, for one visit and for the paired design. Var/mean: variance-to-mean ratio of the counts.}\label{tab:pm}
\begin{tabular}{lrrrrrrr}
\toprule
 & & & & & \multicolumn{2}{c}{$\lambda^*/\lambda$} & \\
\cmidrule(lr){6-7}
Species & $c$ & $r_1$ & $r$ & $p_{10}$ & One visit & Paired & Var/mean\\
\midrule
CHSP & 0.050 & 1.72 & 0.013 & 0.16 & 0.20 & 0.75 & 1.14 \\
COYE & 0.167 & 1.72 & 0.035 & 0.41 & 0.45 & 0.82 & 1.23 \\
GWWA & 0.145 & $\infty$ & 0.030 & 0.37 & 0.40 & 0.82 & 1.39 \\
OVEN & 0.464 & 1.19 & 0.064 & 0.72 & 0.75 & 0.96 & 0.59 \\
REVI & 0.201 & 1.26 & 0.015 & 0.31 & 0.33 & 0.53 & 0.93 \\
TUTI & 0.076 & 1.43 & 0.012 & 0.18 & 0.20 & 0.66 & 1.10 \\
WBNU & 0.103 & 0.51 & 0.012 & 0.20 & 0.23 & 0.72 & 0.98 \\
WOTH & 0.170 & $\infty$ & 0.014 & 0.28 & 0.28 & 0.68 & 1.52 \\
\bottomrule
\end{tabular}
\end{table}

\end{document}